%% file: general.tex
\documentclass[acmsmall,nonacm,screen]{acmart}

\AtBeginDocument{}

\renewcommand\footnotetextcopyrightpermission[1]{}

\usepackage{algorithm}
\usepackage[noend]{algpseudocode}
\usepackage{array}
\usepackage{tabularx}
\usepackage{listings}
\usepackage{wrapfig}
\usepackage{tikz}
\usetikzlibrary{positioning,fit,backgrounds,shadows,arrows.meta,automata}
\usepackage[linguistics]{forest}
\usepackage{pifont}
\usepackage{relsize}
\usepackage{enumitem}
\setlist{leftmargin=*, topsep=3pt, itemsep=1pt, parsep=0pt}

\definecolor{lstkey}{RGB}{0,51,153}
\definecolor{lstdeco}{RGB}{153,77,0}
\definecolor{lststring}{RGB}{0,115,0}
\definecolor{lstcomment}{RGB}{110,110,110}
\definecolor{lsthl}{RGB}{255,232,170}
\definecolor{lstbg}{RGB}{244,244,244}
\definecolor{lstnote}{RGB}{80,80,80}
\makeatletter
\newenvironment{btHighlight}[1][]
  {\begingroup\tikzset{bt@Highlight@par/.style={#1}}\begin{lrbox}{\@tempboxa}}
  {\end{lrbox}\bt@HL@box[bt@Highlight@par]{\@tempboxa}\endgroup}
\newcommand\btHL[1][]{\begin{btHighlight}[#1]\bgroup\aftergroup\bt@HL@endenv}
\def\bt@HL@endenv{\end{btHighlight}\egroup}
\newcommand{\bt@HL@box}[2][]{\tikz[#1]{%
  \pgfpathrectangle{\pgfpoint{1pt}{0pt}}{\pgfpoint{\wd #2}{\ht #2}}\pgfusepath{use as bounding box}%
  \node[anchor=base west, fill=lsthl, outer sep=0pt, inner xsep=1pt, inner ysep=0pt, rounded corners=2pt,
        minimum height=\ht\strutbox+1pt, #1]{\raisebox{1pt}{\strut}\strut\usebox{#2}};}}
\makeatother
\lstdefinestyle{py}{
  language=Python, basicstyle=\ttfamily\footnotesize, columns=fixed, basewidth=0.5em, keepspaces=true,
  keywordstyle=\color{lstkey}\bfseries, stringstyle=\color{lststring},
  commentstyle=\color{lstnote},
  morekeywords={async,await}, moredelim=[s][\color{lstdeco}]{@}{\ },
  moredelim=**[is][\btHL]{`}{`},
  numbers=left, numberstyle=\scriptsize\color{lstcomment}, numbersep=6pt, xleftmargin=1.8em,
  backgroundcolor=\color{lstbg}, frame=single, framerule=0pt, rulecolor=\color{lstbg}, framesep=3pt,
  aboveskip=0.6\baselineskip, belowskip=0.3\baselineskip,
  escapeinside={(*}{*)}, showstringspaces=false, upquote=true,
}
\newcommand{\tool}{\texorpdfstring{\mbox{\textsc{\(\alpha\)-Smith}}}{α-Smith}}
\DeclareRobustCommand{\cname}[1]{\ifmmode\mathsf{#1}\else\textsf{\textbf{#1}}\fi}
\newcommand{\code}[1]{\textscale{0.88}{\texttt{#1}}}
\newcommand{\Int}{\mathsf{int}}
\newcommand{\Bool}{\mathsf{bool}}
\newcommand{\Str}{\mathsf{str}}
\newcommand{\obs}{\mathit{obs}}
\newcommand{\eval}[1]{\llbracket #1\rrbracket}
\newcommand{\upd}{\oplus}
\newcommand{\sample}{\mathrel{\stackrel{\$}{\leftarrow}}}
\newcommand{\parabf}[1]{\noindent\textbf{\textit{#1}}}
\newcommand{\logichunter}{LogicHunter}
\newcommand{\fuzzall}{Fuzz4All}

\begin{document}

\title{\tool{}: Workflow-Level Fuzzing for Agent Frameworks}

\author{Yifan Xiong}
\affiliation{%
  \institution{University of Illinois Urbana-Champaign}
  \city{Urbana}
  \country{USA}
}
\email{yifanx14@illinois.edu}

\author{Hongyuan Liang}
\affiliation{%
  \institution{University of Illinois Urbana-Champaign}
  \city{Urbana}
  \country{USA}
}
\email{liang94@illinois.edu}

\author{Zhenpeng Chen}
\affiliation{%
  \institution{Tsinghua University}
  \city{Beijing}
  \country{China}
}
\email{zpchen@tsinghua.edu.cn}

\author{Yiling Lou}
\affiliation{%
  \institution{University of Illinois Urbana-Champaign}
  \city{Urbana}
  \country{USA}
}
\email{yilingl@illinois.edu}

\begin{abstract}

Agent applications are commonly built on top of agent frameworks, such as LangGraph and Microsoft Agent Framework, which provide reusable APIs as building blocks for such applications. Agent developers typically design an agent \emph{workflow}, which serves as a high-level blueprint of the application logic, and then implement it as an executable agent application by composing framework APIs. Therefore, bugs in agent frameworks can severely compromise the reliability of downstream agent applications. However, when applied to agent frameworks, existing fuzzing techniques primarily target individual APIs in isolation, much like unit testing, and thus overlook bugs arising from the interactions among APIs.
In this work, we propose \tool{}, the first \emph{workflow-level} generation-based fuzzing technique for agent frameworks. Analogous to system-level testing, workflow-level fuzzing generates diverse workflows and instantiates them as equivalent agent applications, thus exercising a wider range of framework API interactions. At its core, \tool{} introduces a \emph{unified workflow language} that captures common mechanisms across heterogeneous agent frameworks, providing a framework-agnostic foundation for test generation and oracle construction. Built on this language, \tool{} employs contract-guided synthesis to efficiently generate complex yet well-formed workflows and translates them into equivalent agent applications using the framework under test. To provide a reliable test oracle, we enable differential testing by defining a reference semantics for our workflow language, specifying the expected execution behavior of each workflow. Any deviation from the expected behavior during the actual execution of the agent application reveals an underlying framework bug.
We evaluate \tool{} on seven widely used agent frameworks. Compared with the best state-of-the-art baseline, \tool{} detects 4.5 times as many bugs within a 24-hour budget per framework, with substantially higher bug detection precision (100\% vs. 26\%), and achieves 1.7--19.5 times the edge coverage. With further fuzzing campaigns, \tool{} reveals a total of 108 framework bugs, none of which are detected by the existing baselines. Among them, 89 are previously unknown, of which 44 have been confirmed and 27 have been fixed by framework developers.
\end{abstract}

\maketitle

\input{sections/introduction}

\input{sections/background}

\input{sections/approach}

\input{sections/evaluation}

\input{sections/threats}

\input{sections/conclusion}

\input{sections/data_availability}

\bibliographystyle{ACM-Reference-Format}
\bibliography{references}

\end{document}

%% file: sections/introduction.tex
\section{Introduction}
\label{sec:introduction}
Recent advances in large language models (LLMs) have accelerated the adoption of agent applications across diverse domains. These applications are commonly built on agent frameworks, such as LangGraph~\cite{langgraph-graph}, Microsoft Agent Framework~\cite{microsoft-workflows}, and Google Agent Development Kit~\cite{adk-graph}. An agent framework provides reusable APIs as the building blocks of an application and a runtime that executes it. With such a framework, a developer typically designs a \emph{workflow}, which serves as a high-level blueprint of the application logic by specifying how individual steps (e.g., agent loops, tool calls, requests for human input, and ordinary computations) are orchestrated, and then implements it as an executable agent application using framework APIs.

Bugs in agent frameworks can thus undermine the reliability of downstream agent applications. While some of these bugs cause crashes or hangs, most are silent, e.g., causing a run to produce incorrect task outputs or perform an action twice without any explicit error~\cite{agent-framework-study}. Recent studies have started to analyze~\cite{agent-framework-study, zhang2026understanding} and detect~\cite{logichunter} bugs in agent frameworks. Despite these initial efforts, testing agent frameworks still poses two fundamental challenges.

\emph{Challenge I: Generating complex and valid agent applications.} Existing fuzzers applicable to agent frameworks, whether specialized like \logichunter{}~\cite{logichunter} or general-purpose like \fuzzall{}~\cite{fuzz4all}, primarily perform \emph{API-level testing}. Like unit testing, they generate inputs that target individual APIs in isolation. However, practical agent applications implement complex workflows by composing multiple framework APIs, and many framework bugs arise only from the interactions among APIs~\cite{agent-framework-study}, which can hardly be triggered by API-level testing. Exposing such bugs thus calls for generating diverse, complex, and valid agent applications. However, agent frameworks differ substantially in their implementation (e.g., programming languages and APIs), making it challenging to develop a general approach for generating such applications across frameworks. Moreover, most randomly composed applications are invalid, as arbitrarily combined parts violate constraints (e.g., parallel steps update the same data), and either fail to execute or exhibit ill-defined behavior.

\emph{Challenge II: Constructing reliable oracles for silent semantic bugs.} While bugs with explicit symptoms (e.g., crashes or hangs) are easy to detect, recent studies reveal that most agent framework bugs manifest as silent semantic failures~\cite{logichunter,agent-framework-study}, where an agent application can run to completion but behaves incorrectly (e.g., producing wrong results). General-purpose fuzzers such as \fuzzall{}, which by default incorporate conventional crash detection, are limited in detecting such bugs, while the specialized fuzzer \logichunter{} relies entirely on LLMs for oracle generation, which can be unreliable. Differential testing~\cite{differential}, which compares execution behaviors across semantically equivalent implementations, offers a promising alternative given the availability of multiple agent frameworks that provide similar functionality. However, directly comparing the execution behaviors of semantically equivalent agent applications implemented with different frameworks can still be unreliable: when their behaviors differ, it is unclear which underlying framework is buggy, and when the frameworks share the same bug, no discrepancy may arise. Therefore, a key challenge remains to establish a reliable and objective standard for determining whether a generated agent application behaves correctly, thereby enabling bug detection in the underlying frameworks.

To address these challenges, our key insight is that workflows can serve as a common intermediate representation that captures the high-level semantics of agent applications, providing a unified foundation for both synthesizing valid agent applications and reasoning about their expected execution behaviors across different frameworks. Based on this insight, we propose \tool{}, the first \emph{workflow-level} generation-based fuzzing technique for agent frameworks. Much like system-level testing, workflow-level fuzzing generates diverse workflows first, and then instantiates them as equivalent agent applications, thereby exercising framework APIs in combination. In particular, we design a \emph{unified workflow language} to represent workflows in a framework-agnostic manner. The language distills common mechanisms from mainstream agent frameworks into a set of components, i.e., atoms that perform individual operations and composites that orchestrate the execution of other components. Built on the workflow language, \tool{} fuzzes agent frameworks in two stages.
\emph{(1) Contract-guided workflow synthesis.} To generate complex and valid applications, we design a contract system for the workflow language. Like a type system, it defines an inference rule for each component to derive a contract specifying the input requirements and execution effects of every component instance in a workflow, and deems the workflow ill formed if any such contract cannot be inferred. Guided by this contract system, \tool{} efficiently synthesizes complex yet well-formed workflows and translates each of them into an equivalent agent application implemented with the framework under test, yielding complex and valid applications for every framework.
\emph{(2) Differential oracle construction.} To obtain a reliable  oracle, we define a formal \emph{reference semantics} for the workflow language, based on which a lightweight reference interpreter computes
the reference execution of any well-formed workflow. This reference execution serves as a unified and objective standard for all equivalent applications of the workflow. By comparing the actual execution of each application against the reference execution, \tool{} can detect silent semantic bugs beyond crashes or hangs in the underlying framework.

We evaluate \tool{} on seven widely used agent frameworks across Python and TypeScript, including LangGraph~\cite{langgraph-graph}, Google Agent Development Kit~\cite{adk-graph}, and Microsoft Agent Framework~\cite{microsoft-workflows}.
Within a 24-hour budget per framework, \tool{} detects 63 distinct framework bugs with 100\% precision, while the best baseline, \logichunter{}, despite being given more time, detects only 14 bugs at a much lower precision of 26\%. Besides bug detection, the tests generated by \tool{} achieve 1.7--19.5 times the edge coverage of those generated by the best baseline, indicating its effectiveness in exploring complex interactions among framework APIs.
We also analyze the characteristics of the bugs detected by \tool{}: with further fuzzing campaigns, \tool{} detects 108 distinct bugs in total, none of which can be detected by the state-of-the-art baselines. Among them, 89 are previously unknown, of which framework developers have confirmed 44 and fixed 27. Notably, most of these bugs (78 out of 108) manifest silently, confirming the necessity of our differential oracle. Moreover, our ablation studies confirm the contribution of the key designs in \tool{} to ensuring well-formedness of generated workflows and eliminating false positives in bug detection.

In summary, this paper makes the following contributions:
\begin{itemize}
  \item \textbf{Unified Workflow Language.} We design a unified workflow language that captures the common mechanisms of mainstream agent frameworks in a framework-agnostic representation, providing a general foundation for test generation and oracle construction across frameworks.
  \item \textbf{Workflow-Level Fuzzing.} We propose \tool{}, the first workflow-level fuzzer for agent frameworks. Unlike existing framework fuzzers that target individual APIs, \tool{} exercises diverse compositions and interactions of framework APIs by synthesizing complex yet well-formed workflows and translating them into executable agent applications. Furthermore, \tool{} defines a reference semantics that provides a reliable differential oracle for detecting silent bugs.
  \item \textbf{Real-World Bug Discovery.} On seven widely used agent frameworks, \tool{} shows superior effectiveness over existing techniques. \tool{} detects 108 real-world agent framework bugs, including 89 previously unknown ones, of which 44 have been confirmed and 27 have been fixed.

\end{itemize}

%% file: sections/background.tex
\begin{figure}[t]
\centering
\includegraphics[width=\linewidth]{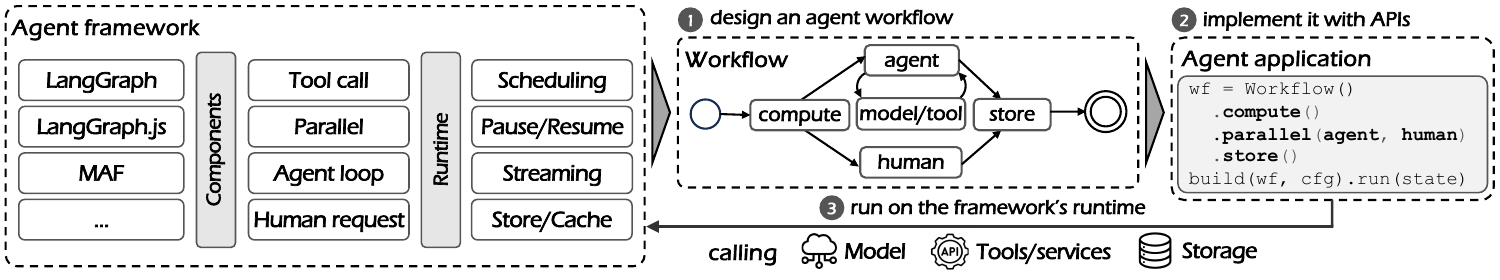}
\caption{Overview of agent frameworks, workflows, and applications.}
\label{fig:agent-frameworks}
\end{figure}

\section{Background and Related Work}
\label{sec:background}
\subsection{Agent Frameworks}
\label{sec:agent-frameworks}
As illustrated in Figure~\ref{fig:agent-frameworks}, an \emph{agent framework} is a software library that provides APIs for building and executing LLM-based agent applications. Widely used frameworks adopt different programming abstractions: graphs of steps, as in LangGraph~\cite{langgraph-graph}, LangGraph.js~\cite{langgraphjs}, Google Agent Development Kit (ADK)~\cite{adk-graph}, Microsoft Agent Framework (MAF)~\cite{microsoft-workflows}, and AutoGen~\cite{autogen}; event-driven steps, as in LlamaIndex Workflows~\cite{llama-workflows} and CrewAI Flows~\cite{crewai-flows}; and chains or pipelines of steps, as in Mastra~\cite{mastra} and Haystack~\cite{haystack}. Typically, an agent developer first designs a \emph{workflow} that specifies the application logic by orchestrating steps (e.g., agent loops, tool calls, requests for human input, and ordinary computations) through composition constructs (e.g., sequences, parallel branches, and loops), and then implements it as an executable \emph{agent application} with framework APIs.

Agent framework APIs provide \emph{components}, the building blocks for implementing individual workflow steps (e.g., agent loops, tool calls, and requests for human input) and composing them into complex workflows (e.g., through sequential or parallel execution).
When an application runs, the \emph{runtime} of the agent framework executes the component instances that make up the application, managing step scheduling, progress streaming, and state storage. It can also checkpoint each run, enabling the run to {resume} from its last checkpoint after {pausing} for human input or {stopping} due to failures. For both components and the runtime, an agent framework often offers several alternatives for implementation, e.g., graph-based or functional APIs for expressing the same workflow and in-memory or database-backed storage for its checkpoints. Regardless of these implementation choices, an application should exhibit the same behavior, as specified by its workflow.

\subsection{Fuzzing}
\label{sec:fuzzing}
Fuzzing is an automated software testing technique that generates and executes a large number of test inputs to uncover software bugs~\cite{fuzzing-survey}. Based on how test inputs are generated, fuzzing techniques can be broadly classified into mutation-based and generation-based fuzzing. Mutation-based fuzzers such as AFL~\cite{afl} derive new inputs by mutating existing ones, whereas generation-based fuzzers typically rely on a predefined input model that specifies the structure and constraints of valid inputs. To date, researchers have built domain-specific fuzzers across diverse software systems, such as Csmith~\cite{csmith} and YARPGen~\cite{yarpgen} for compilers, SQLancer~\cite{sqlancer} for database engines, CRADLE~\cite{cradle} and LEMON~\cite{lemon} for deep-learning libraries, and NNSmith~\cite{nnsmith} for deep-learning compilers. This work proposes \tool{}, the first workflow-level generation-based fuzzing technique for agent frameworks. \tool{} designs a unified workflow language as the input model to generate complex yet well-formed agent workflows, which are then translated into equivalent agent applications.

In addition to generating test inputs, a fuzzer requires a test oracle to determine whether the program behaves correctly on each generated input. While explicit errors (e.g., crashes) are easy to detect, identifying silent semantic bugs is more challenging, as the expected behavior on the generated inputs is often unknown. Differential testing~\cite{differential} addresses this oracle problem by comparing the behavior of multiple implementations that are expected to be semantically equivalent. For agent frameworks, although agent applications implementing the same workflow with different frameworks are expected to exhibit the same behaviors, directly comparing them can be unreliable: when their behaviors differ, it is unclear which underlying framework is buggy, and when the frameworks share the same bug, no discrepancy may arise. To enable reliable differential testing, \tool{} instead compares the actual execution of each generated application with the reference execution of its workflow, which is determined by a formal reference semantics for the workflow language and serves as a reliable and objective standard.

\subsection{Testing Agent Applications and Frameworks}
\label{sec:existing-testing}

For agent applications, existing work has been focusing on evaluating their end-to-end task-solving capabilities~\cite{agent-eval-survey} or white-box test generation for agent harness~\cite{harnesstester}. Agent frameworks, on the other hand, allow developers to implement their own workflows as agent applications. Bugs in agent frameworks can therefore undermine the reliability of the applications built upon them. Moreover, recent studies~\cite{agent-framework-study, logichunter} find that the majority of these bugs manifest as silent semantic failures rather than explicit errors like crashes, which makes them hard to detect without knowing the expected behavior. To the best of our knowledge, \logichunter{}~\cite{logichunter} is the only existing testing technique specifically designed to detect such semantic bugs in agent frameworks. \tool{} is different from \logichunter{} in both test granularity and oracle design. First,  \logichunter{} operates at the \emph{API level}, generating tests for individual framework APIs in isolation. Such testing resembles unit testing and may miss bugs arising from complex interactions among multiple APIs. In contrast, \tool{} focuses on \emph{workflow-level testing}, analogous to system-level testing, by generating entire agent workflows and instantiating them as equivalent agent applications, which exercise framework APIs in combination. Second, the oracle of \logichunter{} relies entirely on LLM-based reasoning, which may produce unreliable judgments, whereas \tool{} constructs a deterministic differential oracle that compares the actual execution of each application with the reference execution of its  workflow, thereby achieving substantially higher bug detection precision.

\input{sections/motivation}

%% file: sections/motivation.tex
\begin{figure}[t]
\input{pics/motivation}
\caption{A generated workflow, its equivalent application implemented with MAF, and  buggy code in MAF.}
\label{fig:motivating}
\end{figure}
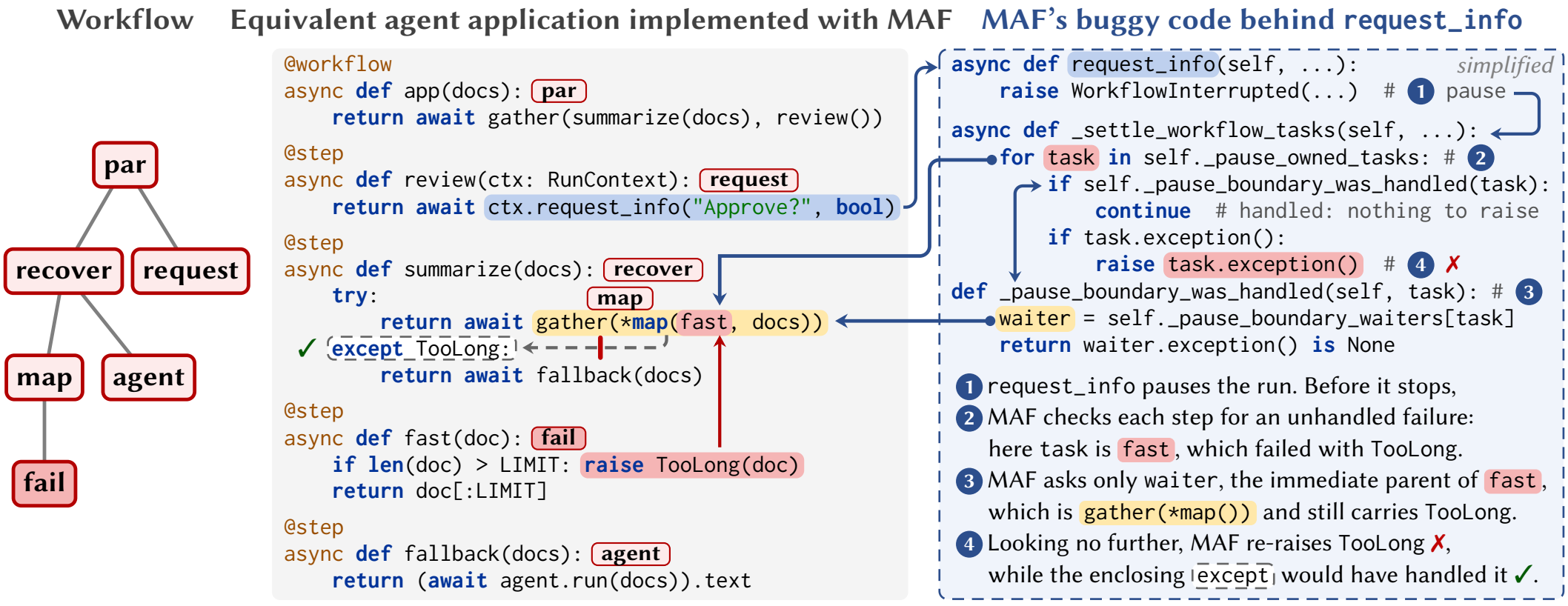

\section{Motivating Example}

Figure~\ref{fig:motivating} first illustrates a workflow generated by \tool{} and the equivalent agent application implemented with the framework MAF~\cite{microsoft-workflows}. The workflow specifies the logic of an agent application for document summarization, with the root node (\emph{par}) executing two branches in parallel. The left branch summarizes a batch of documents within a recovery construct (\emph{recover}). It first summarizes each document (\emph{map}) with a fast summarizer, which fails if a document is too long (\emph{fail}). Upon failure, the recovery handler invokes a fallback agent to summarize the entire batch (\emph{agent}). Meanwhile, the right branch pauses for human review (\emph{request}). The code snippet of the equivalent application illustrates how each workflow node is implemented with MAF, e.g., \code{ctx.request\_info} implements the \emph{request} node (request for human review).

\parabf{The Triggered Bug in MAF.}
This workflow triggers a real-world bug in MAF. As the workflow specifies, when the summarizer fails, the recovery handler invokes the fallback agent to summarize the documents, while the right branch pauses for human review. Since the failure has already been handled, the workflow should resume and complete successfully upon receiving the human response. However,  the resulting agent application unexpectedly aborts due to the failure of the summarizer. The root cause lies in MAF code behind \code{request\_info} (right of Figure~\ref{fig:motivating}). When an application pauses for human input, MAF stops its run and later resumes it from a checkpoint (\ding{182}). Since stopping the run cancels unfinished work, MAF checks whether any failure remains unhandled to prevent such failures from being silently discarded (\ding{183}). However, when determining whether a failure is handled, MAF checks only the immediate parent of the failed node rather than all its enclosing nodes (\ding{184}). Here, MAF checks only the \emph{map}, which still carries the failure of the summarizer, and never the enclosing \emph{recover}, which would have handled it. Consequently, MAF incorrectly treats the failure as unhandled and re-raises it (\ding{185}), aborting the run and losing the pending human review. We reported this bug, which the developers confirmed.

\parabf{Why the Bug Is Hard to Detect.}
Detecting this bug poses two challenges. First, triggering the bug requires a specific composition of framework APIs: a failure within a \emph{map} under a \emph{recover}, combined with a \emph{request} in a parallel branch. Notably, removing any node from the generated workflow cannot trigger the bug. Although these components are individually common, API-level testing is unlikely to exercise such complex interactions. Second, detecting the bug requires an oracle that determines the expected behavior of the entire workflow. A failed execution alone does not indicate a framework bug, as a workflow may raise a failure on purpose to signal a situation it cannot handle, leaving it to a handler or to its caller. An effective oracle must distinguish such legitimate failures from incorrect ones based on what the composed workflow specifies.

%% file: pics/motivation.tex
\definecolor{treeedge}{RGB}{179,0,0}\definecolor{treefill}{RGB}{253,235,235}
\definecolor{treefail}{RGB}{245,181,181}\definecolor{treegray}{RGB}{127,127,127}
\definecolor{hlapi}{RGB}{190,208,238}\definecolor{mafbg}{RGB}{240,244,251}\definecolor{mafedge}{RGB}{44,78,140}
\newcommand{\btHLapi}{\btHL[fill=hlapi]}\newcommand{\btHLfail}{\btHL[fill=treefail]}
\lstdefinestyle{card}{style=py, moredelim=**[is][\btHL]{<<}{>>}, moredelim=**[is][\btHLapi]{<:}{:>}, moredelim=**[is][\btHLfail]{<!}{!>},
  basicstyle=\ttfamily\fontsize{6.1}{6.6}\selectfont, lineskip=-1pt, escapechar=|, numbers=none, xleftmargin=0pt,
  aboveskip=0pt, belowskip=0pt, frame=none, framesep=0pt, backgroundcolor=}
\tikzset{
  card/.style={fill=lstbg, rounded corners=2pt, inner xsep=3pt, inner ysep=1.5pt, outer sep=0pt, anchor=north west},
  tag/.style={draw=treeedge, line width=0.4pt, fill=treefill, rounded corners=1.5pt, inner xsep=2.4pt, inner ysep=0.3pt,
    outer sep=0pt, text height=4.05pt, text depth=1.0pt, font=\sffamily\bfseries\fontsize{5.9}{5.9}\selectfont},
  tnode/.style={draw=treeedge, line width=0.9pt, fill=treefill, rounded corners=2pt, inner xsep=2.5pt, inner ysep=2.4pt,
    outer sep=0pt, text height=5.1pt, text depth=1.3pt, font=\sffamily\bfseries\fontsize{7.2}{7.2}\selectfont},
  tedge/.style={draw=treegray, line width=0.9pt},
  head/.style={anchor=base west, inner sep=0pt, outer sep=0pt, text=black!75,
    font=\sffamily\bfseries\fontsize{7.6}{7.6}\selectfont},
  num/.style={circle, fill=mafedge, text=white, inner sep=0pt, minimum size=6.8pt, outer sep=0pt,
    font=\sffamily\bfseries\fontsize{5.4}{5.4}\selectfont},
  chip/.style={solid, fill=lsthl, rounded corners=1.5pt, inner xsep=1.2pt, inner ysep=0.5pt, outer sep=0pt,
    text height=4.2pt, text depth=1.0pt, text=black, font=\ttfamily\upshape\mdseries\fontsize{6.1}{6.1}\selectfont},
  scan/.style={mafedge, line width=0.9pt, rounded corners=2.5pt, -{Stealth[length=3.2pt, width=3.6pt]}}}
\newcommand{\mtag}[2][]{\tikz[baseline=(n.base)]\node[tag, solid, #1](n){#2};}
\newcommand{\ftag}[2][]{\hspace{1.8pt}\smash{\raisebox{0.15pt}{\mtag[#1]{#2}}}}
\newcommand{\pnum}[1]{\smash{\tikz[baseline=(n.base)]\node[num, solid](n){#1};}}
\newcommand{\chip}[2][]{\smash{\tikz[baseline=(n.base)]\node[chip, #1](n){#2};}}
\newcommand{\chipf}[1]{\chip[fill=treefail]{#1}}
\newcommand{\chipd}[1]{\chip[fill=white, draw=black!60, densely dashed, line width=0.5pt]{#1}}
\newcommand{\skipbox}[1]{\hspace{-1.25pt}\smash{\tikz[baseline=(n.base)]\node[draw=black!60, densely dashed,
  line width=0.5pt, fill=white, rounded corners=1.5pt, inner xsep=1pt, inner ysep=0.5pt, outer sep=0pt, text height=4.2pt,
  text depth=0.6pt](n){#1};}\hspace{-1.25pt}}
\newcommand{\ok}{\textcolor{green!35!black}{\ding{51}}}\newcommand{\bad}{\textcolor{red!75!black}{\ding{55}}}
\newsavebox{\cardapp}\newsavebox{\figall}
\begin{lrbox}{\cardapp}\begin{minipage}{155.55pt}
\begin{lstlisting}[style=card]
@workflow
async def app(docs):|\ftag{par}|
    return await gather(summarize(docs), review())
\end{lstlisting}\vspace{2.5pt}
\begin{lstlisting}[style=card]
@step
async def review(ctx: RunContext):|\ftag{request}|
    return await <:ctx.request_info("Approve?", bool):>
\end{lstlisting}\vspace{2.5pt}
\begin{lstlisting}[style=card]
@step
async def summarize(docs):|\ftag{recover}|
    try:
        return await <<gather(*map(<!fast!>, docs))>>
    |\skipbox{\textcolor{lstkey}{\bfseries except} TooLong:}|
        return await fallback(docs)
\end{lstlisting}\vspace{2.5pt}
\begin{lstlisting}[style=card]
@step
async def fast(doc):|\ftag[fill=treefail]{fail}|
    if len(doc) > LIMIT: <!raise TooLong(doc)!>
    return doc[:LIMIT]
\end{lstlisting}\vspace{2.5pt}
\begin{lstlisting}[style=card]
@step
async def fallback(docs):|\ftag{agent}|
    return (await agent.run(docs)).text
\end{lstlisting}
\end{minipage}\end{lrbox}
\newsavebox{\mafa}\newsavebox{\mafb}\newsavebox{\mafc}
\begin{lrbox}{\mafa}\begin{minipage}{152.5pt}
\begin{lstlisting}[style=card]
async def <:request_info:>(self, ...):
    raise WorkflowInterrupted(...)  # |\pnum{1}| pause
\end{lstlisting}
\end{minipage}\end{lrbox}
\begin{lrbox}{\mafb}\begin{minipage}{152.5pt}
\begin{lstlisting}[style=card]
async def _settle_workflow_tasks(self, ...):
    for <!task!> in self._pause_owned_tasks: # |\pnum{2}|
        if self._pause_boundary_was_handled(task):
            continue  # handled: nothing to raise
        if task.exception():
            raise <!task.exception()!>  # |\pnum{4}| |\bad|
\end{lstlisting}
\end{minipage}\end{lrbox}
\begin{lrbox}{\mafc}\begin{minipage}{152.5pt}
\begin{lstlisting}[style=card]
def _pause_boundary_was_handled(self, task): # |\pnum{3}|
    <<waiter>> = self._pause_boundary_waiters[task]
    return waiter.exception() is None
\end{lstlisting}
\end{minipage}\end{lrbox}
\begin{lrbox}{\figall}\begin{tikzpicture}[x=1pt, y=1pt]
\node[head] (hw) at (13,5) {Workflow};
\node[head] (ha) at (57,5) {Equivalent agent application implemented with MAF};
\node[head, text=mafedge] (hr) at (248,5) {MAF's buggy code behind \texttt{request\_info}};
\node[card] (app) at (67.8,0) {\usebox{\cardapp}};
\path (app.south) ++(0,0.25) coordinate (pb);
\path[fill=mafbg, draw=mafedge, line width=0.5pt, densely dashed, rounded corners=2pt] (237.3,-0.25) rectangle (395.8,0 |- pb);
\tikzset{blk/.style={anchor=north west, inner sep=0pt, outer sep=0pt},
  leg/.style={anchor=base west, inner sep=0pt, outer sep=0pt, font=\sffamily\fontsize{6.3}{6.3}\selectfont}}
\node[anchor=east, inner sep=0pt, text=black!50, font=\sffamily\itshape\fontsize{6.2}{6.2}\selectfont] at (393.2,-4.6) {simplified};
\node[blk] at (240.3,-1.5) {\usebox{\mafa}};
\node[blk] at (240.3,-18.40) {\usebox{\mafb}};
\node[blk] at (240.3,-59.30) {\usebox{\mafc}};
\draw[mafedge, line width=0.8pt, rounded corners=2.5pt, -{Stealth[length=3.2pt, width=3.6pt]}]
  (228.15,-40.30) -- (231.3,-40.30) -- (231.3,-4.8) -- (236.9,-4.8);
\draw[mafedge, line width=0.8pt, rounded corners=2pt, -{Stealth[length=2.8pt, width=3.2pt]}]
  (383.2,-11.4) -- (389.6,-11.4) -- (389.6,-21.70) -- (377.2,-21.70);
\draw[scan] (250.6,-28.30) -- (234.8,-28.30) -- (234.8,-52.70) [sharp corners] -- (181.5,-52.70) -- (181.5,-65.30);
\fill[mafedge] (250.6,-28.30) circle (1.3pt);
\draw[scan] (250.2,-69.20) -- (210.8,-69.20);
\fill[mafedge] (250.2,-69.20) circle (1.3pt);
\draw[mafedge, line width=0.8pt, rounded corners=2pt,
  {Stealth[length=2.8pt, width=3.2pt]}-{Stealth[length=2.8pt, width=3.2pt]}]
  (263.3,-34.90) -- (256.5,-34.90) -- (256.5,-59.40);
\node[tag, anchor=south] at (156.2,-66.30) {map};
\draw[black!60, line width=0.8pt, densely dashed, rounded corners=2pt, -{Stealth[length=2.8pt, width=3.2pt]}]
  (168.00,-72.80) -- (168.00,-76.00) -- (131.4,-76.00);
\draw[red!75!black, line width=1.2pt, line cap=round] (151.20,-78.50) -- (151.20,-73.50);
\node[inner sep=0pt, font=\fontsize{6.4}{6.4}\selectfont] at (76.8,-75.90) {\ok};
\draw[treeedge, line width=0.8pt, -{Stealth[length=3pt, width=3.2pt]}] (181.5,-101.30) -- (181.5,-72.80);
\node[leg] at (241.5,-87.60) {\pnum{1}\,\texttt{request\_info} pauses the run. Before it stops,};
\node[leg] at (241.5,-95.60) {\pnum{2}\,MAF checks each step for an unhandled failure:};
\node[leg] at (249.7,-103.60) {here \texttt{task} is \chipf{fast}, which failed with \texttt{TooLong}.};
\node[leg] at (241.5,-111.60) {\pnum{3}\,MAF asks only \texttt{waiter}, the immediate parent of \chipf{fast},};
\node[leg] at (249.7,-119.60) {which is \chip{gather(*map())} and still carries \texttt{TooLong}.};
\node[leg] at (241.5,-127.60) {\pnum{4}\,Looking no further, MAF re-raises \texttt{TooLong} \bad,};
\node[leg] at (249.7,-135.60) {while the enclosing \chipd{except} would have handled it \ok.};
\path (0,0) -- (0,0 |- app.south) coordinate[pos=0.5] (mid);
\begin{scope}[shift={([yshift=40.5pt]mid)}]
\node[tnode] (par) at (30.5,0) {par};
\node[tnode] (recover) at (14.9,-27) {recover};
\node[tnode] (request) at (47.1,-27) {request};
\node[tnode] (map) at (10,-54) {map};
\node[tnode] (agent) at (36.5,-54) {agent};
\node[tnode, fill=treefail] (fail) at (10,-81) {fail};
\begin{scope}[on background layer]
\draw[tedge] (par) -- (recover) (par) -- (request) (recover) -- (map) (recover) -- (agent) (map) -- (fail);
\end{scope}
\end{scope}
\end{tikzpicture}\end{lrbox}
\noindent\hbox to\linewidth{\hss\usebox{\figall}\hss}%

%% file: sections/approach.tex
\section{Approach}
\label{sec:approach}

\begin{figure}[t]
\centering
\includegraphics[width=0.95\linewidth]{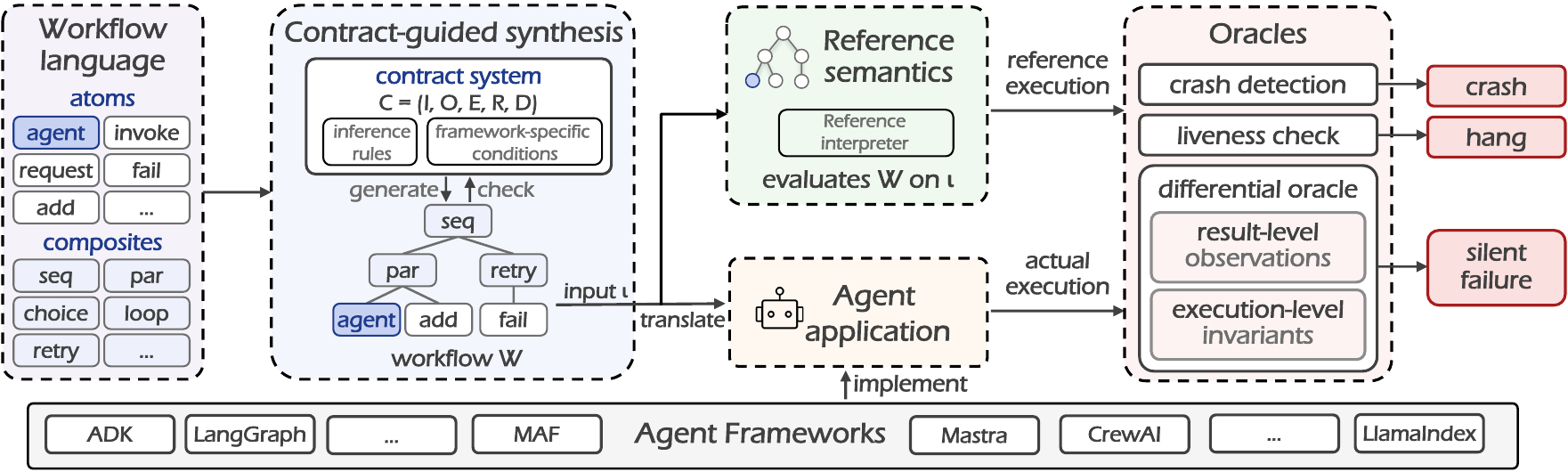}
\caption{Overview of \tool{}.}
\label{fig:approach}
\end{figure}

We propose \tool{}, the first workflow-level generation-based fuzzing technique for agent frameworks. Figure~\ref{fig:approach} presents its overview. \textbf{(1) Unified workflow language design (Section~\ref{sec:workflow-language}).} To provide a general workflow representation for different frameworks, we design a framework-agnostic domain-specific language whose components capture the common workflow mechanisms in  mainstream agent frameworks. The language defines a grammar for specifying workflow structures, which serves as a unified foundation for both test generation and oracle construction across different agent frameworks.
\textbf{(2) Contract-guided workflow synthesis (Section~\ref{sec:workflow-synthesis}).} Based on the workflow language, we design a contract system that constrains workflow compositions and guides \tool{} to synthesize complex yet well-formed workflows. For each synthesized workflow, \tool{} also generates a test input specifying how the workflow is exercised. The synthesized workflow is then translated into an equivalent agent application implemented with the framework under test. By running the agent application on the generated input, \tool{} systematically exercises diverse and complex interactions among framework components.
\textbf{(3) Differential oracle construction (Section~\ref{sec:oracle-construction}).} To detect incorrect executions of the agent application, we formally define the reference semantics of our workflow language, based on which a reference interpreter computes the reference execution of each synthesized workflow on its input. \tool{} then performs differential testing by comparing the actual execution of the agent application with this reference execution, where any discrepancy indicates a bug in the underlying framework. The differential oracle, together with crash and hang detection, enables \tool{} to detect both explicit and silent failures in agent frameworks.

\subsection{Unified Workflow Language Design}
\label{sec:workflow-language}

To provide a general workflow representation for heterogeneous agent frameworks, we design a unified workflow language that abstracts away framework-specific implementation details while capturing their common workflow mechanisms.
Specifically, we study mainstream agent frameworks~\cite{langgraph-graph,langgraphjs,microsoft-workflows,adk-graph,llama-workflows,crewai-flows,mastra,pydantic-graph,haystack,strands,autogen,semantic-kernel,openai-agents,smolagents} through their documentation and source code, and distill their common mechanisms into a framework-agnostic workflow language.

\parabf{Data Model.} In practice, a workflow orchestrates steps such as agent loops, tool calls, requests for human input, and ordinary computations. Agent frameworks often move data between steps in different ways: some keep a shared record that steps read and update~\cite{langgraph-graph,crewai-flows}, some send messages or events~\cite{microsoft-workflows,llama-workflows}, and some pass the output of one step as the input of the next~\cite{adk-graph}. As these ways can all carry the data of a workflow call to every step that needs it, we abstract from how data travels and adopt a classic model of workflow systems, \emph{case data}~\cite{workflow-data-patterns}: data that belongs to one call and that every step that runs in the call may access. The case data of a workflow call is its \emph{state} \(s\), a mapping from named data items (referred to as \emph{fields}) to values of supported types (e.g., \(\Int\), \(\Bool\), or \(\Str\)).
A step reads some fields of the current state and produces an \emph{update} \(u\), a partial state, and \(s\upd u\) is \(s\) with the fields of \(u\) overwritten. Data that outlives a call, as in the database of the application, is kept in a \emph{heap}, which maps addresses to values and persists across successive workflow calls.

\parabf{Grammar.} In our language, a workflow is represented as a tree. We define the workflow language with twelve atoms and nine composites: the leaf nodes of a workflow are \emph{atoms} (\(a\)) that model its individual steps and perform single operations, while the internal nodes are \emph{composites} that decide the execution of their children, including which children to execute, how often, in what order, and on which data. A workflow (\(W\)) is thus either an atom or a composite of smaller workflows, as the following grammar defines:
\[
\setlength{\jot}{1pt}
\begin{aligned}
a ::= {}& \cname{add}(x,\delta) \mid \cname{assign}(y,c) \mid \cname{render}(x,y) \mid \cname{length}(x,y) \mid \cname{invoke}(t,b,y) \mid \cname{put}(p,x) \\
 &\mid \cname{get}(p,y,c) \mid \cname{store}_q(x,y) \mid \cname{fail}_q(f,x) \mid \cname{request}_q(y) \mid \cname{flaky}_q(x) \mid \cname{agent}_q(T,P,y), \\
W ::= {}& a \mid \cname{seq}(W,W) \mid \cname{par}(W,W) \mid \cname{choice}(f,W,W) \mid \cname{recover}(W,W) \mid \cname{sub}(W) \\
 &\mid \cname{repeat}(n,W) \mid \cname{loop}(f,n,W) \mid \cname{retry}(n,W) \mid \cname{map}(x,i,W),
\end{aligned}
\]
where \(x\) is a field that a node reads, \(y\) one that it writes, \(f\) a boolean field that decides a choice or a loop and \(i\) one that receives an index, \(\delta\) and \(c\) are constants, \(p\) is an address, and \(n\) is a positive count. A \emph{component} is one of these constructs with its parameters left open, and a \emph{node} is an instance of a component in a workflow, with every parameter fixed to a concrete field, constant, or address. Different node instances of one component may thus read and write different fields or the same one. Each node is uniquely identified by its path \(q\) from the root, allowing any action performed in a call  (e.g., raising a failure or consuming a reply) to be attributed to the corresponding node.

\parabf{Atom Definition.} Each atom represents a basic mechanism commonly supported by agent frameworks and is implemented using framework APIs. Beyond model invocation, agent frameworks provide a range of essential mechanisms, including tool invocation, human interaction, failure handling, persistent storage, and data manipulation. These mechanisms govern how an agent receives inputs, interacts with its environment, and processes its outputs, so bugs in any of them can compromise agent behavior. To systematically exercise these mechanisms, our workflow language defines the following types of atoms:

\begin{itemize}[leftmargin=*,topsep=2pt,itemsep=1pt]
\item \emph{Agents.} As a core mechanism in agent frameworks, \(\cname{agent}_q(T,P,y)\) represents a basic agent execution primitive that runs the built-in agent loop of the framework. It passes the fields \(P\) to the model, parses the tool calls in each model reply, and executes them on tools \(T\). The final answer generated by the model, which can cite the tool results and the fields of \(P\), is written to \(y\).

\item \emph{Tools.} To exercise the tool invocation mechanisms of  frameworks, our workflow language also supports direct tool calls. Specifically, \(\cname{invoke}(t,b,y)\) calls a tool \(t\) outside an agent loop and writes its result to \(y\), where the binding \(b\) maps each argument to a field or a constant. Each tool is a small typed function generated with the workflow to compute, compare, or convert values.

\item \emph{Human Interaction.} To exercise the interruption and resumption mechanisms of frameworks, our workflow language models human interactions through a request atom. Specifically, \(\cname{request}_q(y)\) pauses workflow execution until a human response is received and then resumes execution from the last checkpoint. Since we focus on testing these mechanisms rather than the content of human responses, we abstract the human response as an integer, which is written to \(y\).

\item \emph{Failures.}  To exercise the failure-handling mechanisms of  frameworks (e.g., retries, error handlers, and resumption of failed runs), our workflow language introduces two atoms that deliberately trigger failures. Specifically, \(\cname{fail}_q(f,x)\)  injects a \emph{program failure} by design when the boolean field \(f\) holds, just as an agent application raises an exception on purpose, for instance to reject an invalid request; \(\cname{flaky}_q(x)\) simulates an unreliable service that may fail transiently. When no failure occurs, both atoms return the original value of the input field \(x\).

\item \emph{Storage.} To exercise the persistent data management mechanisms of  frameworks, our workflow language introduces three storage atoms. Specifically, \(\cname{put}(p,x)\) and \(\cname{get}(p,y,c)\) write to and read from a shared address, modeling persistent data such as database contents. If nothing has been written to the address, \(\cname{get}(p,y,c)\) then returns the default value \(c\). Moreover, \(\cname{store}_q(x,y)\) writes \(x\) to a node-specific address and reads it back into \(y\),  modeling data maintained by individual nodes, such as agent conversation history. All three atoms operate on the heap, whose contents must survive successive calls, request pauses, and restores.

\item \emph{Data Operations.} To exercise the data propagation mechanisms of frameworks, our workflow language introduces a set of basic data operations. Specifically, \(\cname{add}(x,\delta)\) adds \(\delta\) to \(x\),  \(\cname{assign}(y,c)\) writes \(c\) to \(y\), and \(\cname{render}(x,y)\) and \(\cname{length}(x,y)\) convert between integers and strings. Since we test framework execution rather than the computation of individual nodes, simple data operations suffice to expose incorrect execution behaviors. For example, a skipped or repeated addition changes the resulting sum, making incorrect node execution or state restoration observable.

\end{itemize}

\parabf{Composite Definition.}
While atoms exercise individual framework mechanisms, composites enable the exploration of complex interactions among these mechanisms, particularly when a framework needs to schedule, checkpoint, and restore the execution of multiple components. Such interactions are critical to framework testing, as many bugs, including the one in our motivating example, manifest only under certain component compositions.
Our workflow language defines nine composites, drawing on both classical structured control flow and commonly supported workflow mechanisms in mainstream agent frameworks. The following four composites provide the fundamental building blocks of structured workflows: \(\cname{seq}(W, W)\) executes its children sequentially, \(\cname{par}(W, W)\) executes its children as parallel branches, \(\cname{choice}(f,W,W)\) selects and executes one child based on the boolean field \(f\), and  \(\cname{loop}(f,n,W)\) executes its child at most \(n\) times while \(f\) holds. Sequence, selection, and iteration are sufficient to express sequential programs~\cite{bohm-jacopini}, and together with parallel execution, they form structured workflow models~\cite{structured-workflows}.
The remaining five composites model additional mechanisms commonly provided by agent frameworks to support failure handling, hierarchical composition, and repeated execution. For failure handling, \(\cname{recover}(W,W)\) executes its first child and, upon failure, executes the second child as an error handler, while \(\cname{retry}(n,W)\) retries its child upon failure, with at most \(n\) execution attempts in total; for hierarchical composition, \(\cname{sub}(W)\) executes its child as a nested workflow; for repeated execution, \(\cname{repeat}(n,W)\) executes its child \(n\) times, while \(\cname{map}(x,i,W)\) executes its child once for each index below the value of field \(x\) (up to three indices), stores the current index in field \(i\), and combines the resulting state updates field by field in index order, modeling the fan-out mechanism used to process data collections.

\parabf{External Interaction Modeling.} To control the nondeterministic behaviors of external entities involved in a workflow (i.e., humans, external services, and LLMs), our workflow language models their behaviors through \emph{scripted replies}, i.e., predefined sequences of replies specified as part of the test input. Specifically, each interacting node \(q\) (i.e., \(\cname{request}\), \(\cname{flaky}\), or \(\cname{agent}\)) is associated with a nonempty reply sequence \(\rho(q)\): integers representing human responses, boolean values determining whether a service fails, or \emph{scripts} modeling LLM behavior during individual invocations of the agent loop. Each agent script specifies a sequence of model turns containing tool calls to \(T\), followed by a final response whose items refer to the results of earlier tool calls or the fields of \(P\).
Whenever a node \(q\) interacts with an external entity, it consumes the next reply in \(\rho(q)\), and \(\rho(q)\) starts over once all its replies are consumed.
As replies are fixed and consumed in order, the number of replies that \(q\) has consumed determines what it has received and receives next, so a \emph{reply counter} \(\kappa_q\) recording such a number suffices to track its external interactions.
Like the heap, reply counters persist across workflow interruptions, restorations, and successive calls, since external interactions that have already occurred cannot be undone by restoring the workflow state. Together, scripted replies and persistent reply counters not only provide a consistent execution environment for differential testing but also make incorrect external interactions (e.g., erroneously repeated model invocations or human requests) observable, even when the resulting workflow states are identical.

\subsection{Contract-Guided Workflow Synthesis}
\label{sec:workflow-synthesis}

The workflow grammar defined in Section~\ref{sec:workflow-language} provides a foundation for systematically generating diverse workflow structures. However, syntactically correct workflows are not necessarily well formed. For example, two nodes may assign conflicting types to the same field, or parallel branches may interfere with each other. To address this challenge, we design a contract system that guides \tool{} to synthesize complex workflows that are well formed for the framework under test. For each synthesized workflow, \tool{} further generates its test input and translates the workflow into an equivalent agent application implemented with this framework.

\begin{table}[t]
\caption{Inference rules of the atoms, giving their contracts \((I,O,E,R,D)\) over their parameters, where \(\tau\) is the type of the field \(x\) and \(\tau_c\) the type of the constant \(c\). For the tool \(t\), \(\tau_k\) is the type of its parameter \(k\) and \(\tau_t\) the type of its result. The address \(p_q\) and the reply counter \(\kappa_q\) belong to the node \(q\) alone and hold integers.}
\label{tab:contracts}
\centering
\footnotesize
\setlength{\tabcolsep}{2.4pt}
\resizebox{\linewidth}{!}{%
\begin{tabular}{@{}llllll@{\hspace{8pt}}llllll@{}}
\toprule
Atom & \(I\) & \(O\) & \(E\) & \(R\) & \(D\) & Atom & \(I\) & \(O\) & \(E\) & \(R\) & \(D\) \\
\midrule
\(\cname{add}(x,\delta)\) & \(\{x:\Int\}\) & \(\{x:\Int\}\) & \(\varnothing\) & \(\varnothing\) & \(\varnothing\) & \(\cname{invoke}(t,b,y)\) & \(\{b(k):\tau_k\mid b(k)\text{ a field}\}\) & \(\{y:\tau_t\}\) & \(\varnothing\) & \(\varnothing\) & \(\varnothing\) \\
\(\cname{assign}(y,c)\) & \(\varnothing\) & \(\{y:\Int\}\) & \(\varnothing\) & \(\varnothing\) & \(\varnothing\) & \(\cname{store}_q(x,y)\) & \(\{x:\Int\}\) & \(\{y:\Int\}\) & \(\varnothing\) & \(\{p_q\}\) & \(\{p_q\}\) \\
\(\cname{render}(x,y)\) & \(\{x:\Int\}\) & \(\{y:\Str\}\) & \(\varnothing\) & \(\varnothing\) & \(\varnothing\) & \(\cname{fail}_q(f,x)\) & \(\{f:\Bool,\,x:\Int\}\) & \(\{x:\Int\}\) & \(\{e_q\}\) & \(\varnothing\) & \(\varnothing\) \\
\(\cname{length}(x,y)\) & \(\{x:\Str\}\) & \(\{y:\Int\}\) & \(\varnothing\) & \(\varnothing\) & \(\varnothing\) & \(\cname{flaky}_q(x)\) & \(\{x:\Int\}\) & \(\{x:\Int\}\) & \(\{e_q\}\) & \(\{\kappa_q\}\) & \(\{\kappa_q\}\) \\
\(\cname{put}(p,x)\) & \(\{x:\tau\}\) & \(\varnothing\) & \(\varnothing\) & \(\varnothing\) & \(\{p:\tau\}\) & \(\cname{request}_q(y)\) & \(\varnothing\) & \(\{y:\Int\}\) & \(\varnothing\) & \(\{\kappa_q\}\) & \(\{\kappa_q\}\) \\
\(\cname{get}(p,y,c)\) & \(\varnothing\) & \(\{y:\tau_c\}\) & \(\varnothing\) & \(\{p:\tau_c\}\) & \(\varnothing\) & \(\cname{agent}_q(T,P,y)\) & \(\{z:\tau_z\}_{z\in P}\) & \(\{y:\Str\}\) & \(\varnothing\) & \(\{\kappa_q\}\) & \(\{\kappa_q\}\) \\
\bottomrule
\end{tabular}%
}
\end{table}

\subsubsection{Contract System} To guide the construction of well-formed workflows, we design a \emph{contract system} for our workflow language. Like a type system~\cite{pierce2002types}, it uses \emph{inference rules} to derive for each workflow node a \emph{contract} that describes what the node requires and affects, and deems a workflow well formed if a contract can be inferred for it. In our language, a node interacts with the rest of a workflow only by reading and updating the state, raising program failures, and accessing \emph{persistent data}, i.e., heap addresses and reply counters, so a contract characterizes only these interactions. Specifically, a contract \(C=(I,O,E,R,D)\) consists of one precondition, the \emph{input schema} \(I\), and four effects: the \emph{output schema} \(O\), the \emph{failure set} \(E\) of program failures (each written \(e_q\) for the node \(q\) that raises it), and the \emph{read set} \(R\) and \emph{write set} \(D\) of persistent data. Both schemas map state fields to types, and a state \emph{satisfies} \(I\) if it holds the fields of \(I\) with their types, possibly among others. We then say that a node \emph{conforms to} \(C\) if, whenever it runs on a state that satisfies \(I\), it produces upon successful completion an update of exactly the fields and types of \(O\), lets only the failures in \(E\) escape, and reads only the persistent data in \(R\) and writes only those in \(D\).
Such requirements and effects of a node are determined by how its component executes. Accordingly, we define an inference rule for each component based on its execution behavior to derive the contract of the corresponding workflow node. These rules are general, as they hold for every framework, and framework-specific conditions further refine a few of them for frameworks with specialized execution mechanisms.

\parabf{Inference Rules.} For atoms, how a component executes is fully determined by its definition, so Table~\ref{tab:contracts} lists the rule of each atom directly over its parameters, and the contract of a node follows by fixing these parameters. For example, the node \(\cname{add}(x_1,1)\), which adds 1 to the integer field \(x_1\), has the contract \((\{x_1:\Int\},\allowbreak\{x_1:\Int\},\allowbreak\varnothing,\varnothing,\varnothing)\), i.e., it requires and updates an integer field \(x_1\), without raising program failures or accessing persistent data (\(E=R=D=\varnothing\)).

For composites, how a component executes depends on both its definition and its children, so its rule infers the contract of a node from the node parameters and the contracts of its children. Specifically, the inference rule directly uses the node parameters, and the contracts of the children are combined by operations over the contract elements. Such operations include basic set operations (e.g., union \(\cup\) and difference \(\setminus\)). Taking \(\cname{seq}(A,B)\) as an example, its second child \(B\) may read fields written by \(A\), so the precondition of the sequence is \(I_A\cup(I_B\setminus O_A)\).

For some compositions, however, their execution behavior is insufficient to determine contracts, as certain execution effects depend on the design choices of different frameworks. Such compositions thus have no well-defined outcome common to all frameworks. Therefore, our rules exclude them by enforcing the following three classical program properties:

\begin{itemize}[leftmargin=*,topsep=2pt,itemsep=1pt]
\item \emph{Type Consistency.} Children must agree on the types of shared data. Otherwise, a type mismatch may lead to framework-dependent behavior, such as rejecting, converting, or accepting the value. Hence, each set operation is defined only when its operands agree on the types of all shared fields, heap addresses, and reply counters. For example, no contract can be inferred for \(\cname{seq}(A,B)\) if a field required by \(B\) (in \(I_B\)) is written by \(A\) (in \(O_A\)) with another type, as \(I_B\setminus O_A\) is then undefined.

\item  \emph{Definite Assignment.} A composite must update the same fields on every path. A choice or a recovery, however, completes with the update of only one child, and a loop may skip its body, so a field that only the other child or the skipped body writes stays unwritten, and it is then absent, null, or a default value, depending on the framework. Hence, a choice or a recovery requires the fields that only one child writes (\(O_A\mathbin{\triangle}O_B\)), and a loop requires those that its body writes (\(O_A\)), so that each such field keeps its earlier value where it is not updated.

\item \emph{Non-Interference.} Children executing in parallel (i.e., branches of a parallel node or iterations of a map) must not interfere, as their execution order is determined by the framework. Otherwise, if they write the same field, or one writes persistent data that another reads or writes, the outcome may vary with this execution order. Likewise, while a failure in a child discards the state updates of all children, the execution order determines whether other children have already modified persistent data or raised additional failures. Hence, we introduce a restricted union \(\uplus\) and a side condition. For state fields, \(O_A\uplus O_B\) is defined only when the two branches of a parallel node write no common field, while a map needs no such restriction, as it combines the updates of its iterations in index order rather than execution order. For persistent data, the side condition requires the children to satisfy Bernstein's conditions~\cite{bernstein}, under which no child writes data (in \(D\)) that another reads or writes (in \(R\) or \(D\)). For failure sets, \(\uplus\) is defined only if, whenever one child may fail, the others write no persistent data (\(D=\varnothing\)) and raise no other failure.
\end{itemize}

Based on the operations and side conditions, we define the following inference rules for composites, taking the contracts of their children (\(\vdash A:C_A\) and \(\vdash B:C_B\)) as implicit premises. A rule applies only where all its operations are defined and its side condition, if any, holds:
{\allowdisplaybreaks\setlength{\jot}{0pt}
\begin{align*}
\vdash\cname{seq}(A,B) &\;:\; (I_A\cup(I_B\setminus O_A),\ O_A\cup O_B,\ E_A\cup E_B,\ R_A\cup R_B,\ D_A\cup D_B),\\
\vdash\cname{par}(A,B) &\;:\; (I_A\cup I_B,\ O_A\uplus O_B,\ E_A\uplus E_B,\ R_A\cup R_B,\ D_A\cup D_B)\\
&\phantom{\;:\;}\quad \text{if } D_A\cap(R_B\cup D_B)=D_B\cap(R_A\cup D_A)=\varnothing,\\
\vdash\cname{choice}(f,A,B) &\;:\; (\{f:\Bool\}\cup I_A\cup I_B\cup(O_A\mathbin{\triangle}O_B),\ O_A\cup O_B,\ E_A\cup E_B,\ R_A\cup R_B,\ D_A\cup D_B),\\
\vdash\cname{recover}(A,B) &\;:\; (I_A\cup I_B\cup(O_A\mathbin{\triangle}O_B),\ O_A\cup O_B,\ E_B,\ R_A\cup R_B,\ D_A\cup D_B),\\
\vdash\cname{loop}(f,n,A) &\;:\; (I_A\cup\{f:\Bool\}\cup O_A,\ O_A,\ E_A,\ R_A,\ D_A),\\
\vdash\cname{map}(x,i,A) &\;:\; ((I_A\setminus\{i:\Int\})\cup\{x:\Int\},\ O_A,\ E_A\uplus E_A,\ R_A,\ D_A) \quad \text{if } D_A\cap(R_A\cup D_A)=\varnothing,\\
\vdash\omega &\;:\; (I_A,\ O_A,\ E_A,\ R_A,\ D_A) \quad \text{for } \omega\in\{\cname{sub}(A),\cname{repeat}(n,A),\cname{retry}(n,A)\}.
\end{align*}}

\parabf{Framework-Specific Conditions.} Under the general inference rules above, every well-formed workflow has an outcome fixed by how its components execute. However, some frameworks adopt specialized execution mechanisms under which certain well-formed compositions still exhibit different behaviors by design. For example, under the common execution mechanism of a parallel node, both branches execute on the state at the fork, and thus state updates in one branch do not affect reads in the other. CrewAI, however, allows parallel branches to share one mutable state, so that a branch reading a field written by another may observe either the original or the updated value, depending on the execution order. Rather than restricting such compositions for every framework, we add \emph{framework-specific conditions} to the affected rules as further side conditions. For instance, for CrewAI, the rule of a parallel node also requires Bernstein's conditions over the state fields that its children read and write (\(I\) and \(O\)), so that neither child reads a field that the other writes. These conditions restrict only a few compositions involving parallel execution, retries of failed nodes, and resumption of interrupted calls. They apply only to the frameworks that require them, leaving the general inference rules unchanged.
Thus, a framework that requires no such conditions can still be tested with all well-formed workflows, while one that requires them loses only these few compositions.
In summary, a workflow \(W\) is \emph{well formed} if a contract can be inferred for it under the inference rules, i.e., \(\vdash W:C\) for some \(C\), and it is \emph{well formed for a given framework} if it additionally satisfies the corresponding framework-specific conditions.

\setlength{\columnsep}{8pt}
\begin{wrapfigure}[18]{R}{0.47\linewidth}
\vspace{\dimexpr-1.4\baselineskip-9pt}
\begin{minipage}{\linewidth}
\begin{algorithm}[H]
\small
\algrenewcommand\algorithmicindent{1em}
\algrenewcommand\alglinenumber[1]{\footnotesize #1:\hfill}
\captionsetup{labelsep=none}
\caption{}
\label{alg:construct}
\begin{algorithmic}[1]
\Function{Generate}{$N$}
  \State $\Sigma\sample\textsc{Schemas}$
  \State \textbf{repeat} $W\gets\textsc{Gen}(\Sigma,N,\cname{agent})$ \textbf{until} $W\neq\bot$
  \State \Return $(\Sigma,W)$
\EndFunction
\Function{Gen}{$S$, $\beta$, $\nu$}
  \For{$m=1,\ldots,M$}
    \State $\omega\sample\textsc{Pick}(\Omega,\beta,\nu)$;\quad $v\sample\textsc{Params}(\omega,S)$
    \State $k^\star\sample\{1,\ldots,|\omega|\}$
    \For{$k=1,\ldots,|\omega|$}
      \State $\beta_k\sample\textsc{Split}(\beta,k,W_1,\ldots,W_{k-1})$
      \State $S_k\gets\textsc{Avail}(\omega,v,S,C_1,\ldots,C_{k-1})$
      \State $W_k\gets\textsc{Gen}(S_k,\beta_k,\nu \text{ if } k=k^\star \text{ else } \bot)$
      \State $C_k\gets\textsc{Infer}(S_k,W_k)$
    \EndFor
    \State $W\gets\omega(v,W_1,\ldots,W_{|\omega|})$
    \If{$\textsc{Infer}(S,W)\neq\bot$} \Return $W$ \EndIf
  \EndFor
  \State \Return $\bot$
\EndFunction
\end{algorithmic}
\end{algorithm}
\end{minipage}
\end{wrapfigure}

\subsubsection{Contract-Guided Construction Algorithm} Based on the contract system above, Algorithm~\ref{alg:construct} constructs well-formed workflows through top-down generation guided by the inference rules and bottom-up checking under both these rules and the framework-specific conditions. Since contracts depend only on field names and types rather than concrete values, \textsc{Generate} first randomly samples an input schema \(\Sigma\) of typed fields (e.g., \(\{x_1:\Int,\allowbreak\,f_1:\Bool,\allowbreak\,\mathit{text}_1:\Str\}\)) and leaves their values to test input generation (line~2). It then invokes \textsc{Gen} to recursively construct a workflow with at most \(N\) nodes from the components \(\Omega\) of our language, requiring at least one \emph{agent} so that it is an agent workflow, and repeats until \textsc{Gen} succeeds (line~3). \textsc{Gen} takes three parameters: the available fields \(S\), the subtree size budget \(\beta\), and the component \(\nu\) that the subtree must contain (\(\bot\) if none).

\parabf{Top-Down Generation.} \textsc{Gen} first randomly selects a component \(\omega\) within the size budget \(\beta\) using \textsc{Pick}, and samples its parameters \(v\) using \textsc{Params} (line~7). Following the inference rule of \(\omega\), \textsc{Params} ensures that the resulting node reads only available fields in \(S\) and writes either new fields or existing fields with consistent types. For a composite, \textsc{Gen} recursively constructs its children (lines~9--13), allocating the remaining size budget among them using \textsc{Split}. To guide the generation of each child, \textsc{Avail} determines its available fields based on the inference rule of \(\omega\), the available fields \(S\), and the contracts \(C_1,\ldots,C_{k-1}\) of previously generated children (line~11). For example, the second child \(B\) of \(\cname{seq}(A,B)\) can read both \(S\) and the fields \(O_A\) written by \(A\), as reflected by \(I_B\setminus O_A\) in its inference rule. To include the required component \(\nu\), \textsc{Gen} recursively passes \(\nu\) to a randomly selected child of each composite until an atom is selected, which must be \(\nu\) (lines~8 and~12).

\parabf{Bottom-Up Checking.} Once a node and its children are constructed, \textsc{Infer} performs two checks on the generated workflow \(W\) (line~15). First, it checks whether a contract can be inferred for \(W\) under the inference rule of \(\omega\) and the framework-specific conditions, ensuring that \(W\) is well formed for the framework under test. Second, it checks whether the available fields \(S\) satisfy the inferred precondition \(I\), ensuring that \(W\) can execute with the available inputs. The second check is necessary as even a well-formed workflow may require unavailable input fields. For example, if only one branch of a choice writes a field \(y\), the inference rule requires \(y\) to be present in the input state (captured by \(O_A\mathbin{\triangle}O_B\)), so that it retains its original value when the other branch is taken. Such a choice is well formed but is rejected by the second check if \(y\) is absent from \(S\). If either check fails, \textsc{Gen} discards the current construction and retries. Once the attempt limit (\(M\)) is reached, it returns \(\bot\), triggering reconstruction at the parent node. By recursively enforcing both checks, the algorithm ensures that every successfully generated workflow is well formed for the framework under test and requires only the fields provided by the input schema \(\Sigma\).

\subsubsection{Executable Test Generation}
Given a synthesized workflow, \tool{} takes two further steps to construct an executable test for the framework under test: (1) generating a test input to specify how the workflow is exercised, and (2) translating the framework-agnostic workflow into an equivalent agent application implemented with this framework.

\parabf{Test Input Generation.} For each synthesized workflow \(W\), \tool{} generates a test input \(\iota=(\vec{s},\rho,\gamma,r)\), which consists of four elements:
(1) \emph{Call states.} To expose bugs involving data persisted across workflow calls (e.g., checkpoints and cached results), \tool{} generates a call-state sequence \(\vec{s}=s_1,\ldots,s_k\) for \(k\) successive calls by instantiating the fields of the input schema \(\Sigma\) with both ordinary values and edge cases, such as integer boundaries and strings with control characters or template syntax.
(2) \emph{Scripted replies.} To explore diverse yet reproducible external interactions, \tool{} randomly generates one to three replies \(\rho(q)\) for each interacting node \(q\): integers as human responses, booleans deciding whether a service fails, and agent scripts whose tool calls take random arguments, with all values drawn in the same way as those of call states.
(3) \emph{Configuration.} To cover the alternatives that a framework offers for implementing the same workflow, \tool{} samples a framework-specific configuration \(\gamma\), specifying implementation choices such as graph-based or functional workflow APIs, parallel scheduling strategies, and checkpoint storage mechanisms.
(4) \emph{Resumption count.} To exercise the mechanisms for resuming failed runs, \tool{} also introduces a resumption count \(r\), the maximum number of times a failed call is resumed from its last checkpoint. It samples \(r\) from zero to two, covering both single and repeated resumptions.

\parabf{Translating Workflows into Agent Applications.} To exercise the framework under test, each synthesized workflow \(W\) is further translated into an executable agent application through a framework-specific lowering. It maps each workflow component to its corresponding native mechanism, e.g., mapping a recovery to the \code{error\_handler} API in LangGraph. The resulting application is thus an equivalent implementation of \(W\) with the framework under test, i.e., it should exhibit exactly the behavior that \(W\) specifies on every input. \tool{} then runs this application on the generated test input \(\iota\). Since our workflow language is framework-agnostic, one workflow can be translated in this way for any agent framework regardless of its programming language.

\subsection{Differential Oracle Construction}
\label{sec:oracle-construction}
As every synthesized workflow is well formed for the framework under test, its expected behavior is fully determined by how its components execute.  This allows us to formally define a \emph{reference semantics} for the workflow language, based on which a lightweight reference interpreter computes the reference execution of each workflow by recursively evaluating its nodes. Since the reference semantics inherits the framework independence of our language, a single reference interpreter suffices to provide the expected execution results for all frameworks. Following the reference semantics, \tool{} further constructs a \emph{differential oracle} to detect discrepancies between the reference execution of a workflow and the actual execution of its equivalent agent application, where any discrepancy reveals a bug in the framework under test.

\parabf{Reference Semantics.}
Our reference semantics is grounded in the classical semantics of workflow constructs and their commonly documented behaviors across agent frameworks. Following the principles of structured programming~\cite{bohm-jacopini,dijkstra-goto} and structured workflow models~\cite{structured-workflows}, we adopt a compositional approach: the semantics of each composite is defined in terms of the semantics of its children, allowing the reference execution of a workflow to be computed recursively over its tree structure. Specifically, we define the evaluation of a workflow \(W\) over a state \(s\) and a store \(\sigma=(h,\kappa)\), where \(h\) is the heap and \(\kappa\) contains the reply counters. We denote this evaluation as \(\eval{W}(s,\sigma)=(u,\sigma')\), where \(u\) is the resulting state update and \(\sigma'\) is the updated store. If \(W\) fails, its evaluation instead ends with a failure \(e\) and the store that it reaches. Each atom is evaluated according to its behavior defined in Section~\ref{sec:workflow-language}, while each composite combines the evaluations of its children according to its corresponding evaluation rule.

For binary composites, which involve more intricate data flow between their children, we present their evaluation rules below:
\[
\begin{array}{@{}r@{\ }c@{\ }l@{\enspace}l@{}}
\eval{\cname{seq}(A,B)}(s,\sigma) &=& (u_A\upd u_B,\sigma_B) & \text{where } (u_A,\sigma_A)=\eval{A}(s,\sigma),\ (u_B,\sigma_B)=\eval{B}(s\upd u_A,\sigma_A),\\
\eval{\cname{par}(A,B)}(s,\sigma) &=& (u_A\upd u_B,\sigma_B) & \text{where } (u_A,\sigma_A)=\eval{A}(s,\sigma),\ (u_B,\sigma_B)=\eval{B}(s,\sigma_A),\\
\eval{\cname{choice}(f,A,B)}(s,\sigma) &=& ((s\upd u)|_O,\sigma') & \text{where } (u,\sigma')=\eval{A}(s,\sigma) \text{ if } s(f) \text{ holds, else } \eval{B}(s,\sigma),\\
\eval{\cname{recover}(A,B)}(s,\sigma) &=& ((s\upd u)|_O,\sigma') & \text{where } (u,\sigma')=\eval{B}(s,\sigma_A) \text{ if } A \text{ fails with } e\in E_A\\
&&& \text{and reaches } \sigma_A, \text{ else } \eval{A}(s,\sigma).
\end{array}
\]
The validity of the above evaluation rules is ensured by the properties enforced by our contract system. For a sequence, \(B\) is evaluated on the state and store updated by \(A\), and their state updates are combined.
For a parallel node, the non-interference property ensures that the execution outcome is independent of the order of its branches~\cite{bernstein}, allowing the reference interpreter to directly evaluate \(A\) then \(B\) without modeling parallel execution.
For a choice or a recovery, only the completed child's update \(u\) is retained, but the definite assignment property ensures that every field written by only one child (\(O_A\mathbin{\triangle}O_B\)) is present in the initial state \(s\) and thus keeps its original value if left unwritten. Therefore, \((s\upd u)|_O\), which overlays \(u\) on \(s\) and keeps only the fields in \(O=O_A\cup O_B\), yields exactly the update required by the contract. For a recovery, when the body fails with \(e\in E_A\), the handler executes on the initial state \(s\) but uses the store \(\sigma_A\) at the point of failure, since a failure discards state updates but does not undo persistent effects (e.g., database writes or reply consumption).

The remaining composites evaluate their single child once or multiple times. A nested workflow evaluates its child once, while a retry evaluates it again after each failure, up to an attempt limit, with each attempt using the initial state and the store at the previous failure. A repetition evaluates its child a fixed number of times, passing the updated state from one iteration to the next. A loop follows the same process until its loop condition becomes false or the iteration limit is reached. A map evaluates its child once for each index below a count read from the state (at most three), each time using the initial state with the current index, and combines the resulting updates in index order. Since all repeated evaluations are bounded, every evaluation terminates.

To facilitate the comparison between the reference execution of a workflow and the actual execution of its equivalent agent application, we define an \emph{observation} that captures the execution results of a test case. An observation is a tuple \((\theta,\vec{o},j,e,h,\kappa)\), where \(\theta\) indicates the overall execution outcome (success or failure), \(\vec{o}\) contains the returned states of completed calls, \(j\) and \(e\) identify the failing call and its failure (if any), and \(h\) and \(\kappa\) represent the final heap and reply counters, respectively. To compute the reference observation \(\obs(W,\iota)\) for a generated workflow \(W\) and its test input \(\iota\), the reference interpreter evaluates \(W\) on each call state in sequence, preserving the store across calls and consuming scripted replies during external interactions. Upon an unhandled program failure, the reference interpreter resumes the failed call up to the resumption count, preserving completed work and re-executing only the failed atom and subsequent work. If the failure persists, the reference interpreter stops with that failure. In either case, the final reference observation serves as the expected execution result for the equivalent agent application.

\parabf{Oracles.}
\tool{} employs three types of test oracles to detect framework bugs. The first two are conventional oracles for detecting explicit failures (i.e., crashes and hangs), while the third is a novel differential oracle that detects silent semantic failures based on the reference semantics. (1) \emph{Crash Detection.} \tool{} detects native exceptions raised by the framework itself, rather than the program failures that the workflow raises by design. (2) \emph{Liveness Check.} \tool{} detects hangs in which the application stops making progress. To reduce flakiness caused by environmental factors (e.g., high machine load), \tool{} re-executes the test case in a fresh process and reports a hang only if it occurs again. (3) \emph{Differential Oracle.} \tool{} detects silent semantic failures by comparing the actual execution of the equivalent agent application with the reference execution. While the reference observation establishes the expected execution results of this application, comparing results alone is insufficient, given that an incorrect execution may still yield the expected results (e.g., a node may erroneously execute twice without changing the final state). Therefore, \tool{} incorporates two complementary checking mechanisms.

\begin{itemize}[leftmargin=10pt]
\item \emph{Result-level differential checking.} \tool{} compares the observation \((\theta,\vec{o},j,e,h,\kappa)\) of the actual execution with the reference observation \(\obs(W,\iota)\). Any discrepancy between the two is reported as a candidate bug in the framework under test, with which the agent application is implemented.

\item \emph{Execution-level differential checking.} To detect incorrect executions that still yield the expected results, \tool{} uses non-intrusive instrumentation to check whether the actual execution satisfies the invariants established by the reference semantics, which specifically include three types: (i) contract invariants, requiring each node's execution to conform to its statically inferred contract at run time; (ii) interaction invariants, requiring correct external interactions (e.g., a request must not pause twice for the same answer, and a model must receive the results of exactly the tool calls specified in its script); (iii) linearity invariants, requiring each node execution to complete at most once and each completed call to return exactly one state.
\end{itemize}
All violations detected by these oracles are reported as candidate bugs and then triaged manually.

%% file: sections/evaluation.tex
\section{Evaluation}
\label{sec:evaluation}

We evaluate \tool{} with the following three research questions.
\begin{description}
  \item[RQ1 (Comparison).] How does \tool{} compare with existing fuzzing techniques?
  \item[RQ2 (Bug Characteristics).] What are the characteristics of bugs detected by \tool{}?
  \item[RQ3 (Ablation).] How do the key designs of \tool{} contribute to its effectiveness?
\end{description}

\newsavebox{\frameworkstable}
\savebox{\frameworkstable}{\footnotesize\setlength{\tabcolsep}{3pt}\renewcommand{\arraystretch}{0.9}%
\begin{tabular}{@{}lc@{\hspace{1.5pt}}rr@{}}
\toprule
Framework & Language & LOC & Stars \\
\midrule
LangGraph~\cite{langgraph-graph} & Python & 24k & 45.4k \\
MAF~\cite{microsoft-workflows} & Python & 43k & 13.8k \\
ADK~\cite{adk-graph} & Python & 117k & 22.3k \\
LlamaIndex~\cite{llama-workflows} & Python & 54k & 53.0k \\
CrewAI~\cite{crewai-flows} & Python & 75k & 61.2k \\
LangGraph.js~\cite{langgraphjs} & TypeScript & 19k & 3.4k \\
Mastra~\cite{mastra} & TypeScript & 192k & 29.8k \\
\bottomrule
\end{tabular}}
\begin{wraptable}[8]{R}{\wd\frameworkstable}
\vspace{\dimexpr-\intextsep-3.5pt\relax}
\setlength{\abovecaptionskip}{2pt}
\caption{Frameworks under test.}
\label{tab:frameworks}
\usebox{\frameworkstable}
\vspace{-\intextsep}
\end{wraptable}

\parabf{Studied Agent Frameworks.} As shown in Table~\ref{tab:frameworks}, we apply \tool{} to seven widely used agent frameworks, each in the latest release by our experiment time. Together, they have over 220k stars on GitHub and over 500k lines of code in the packages that we test. Beyond popularity and scale, they also offer rich features for building workflows.

\parabf{Baselines.} We include two state-of-the-art fuzzers as our baselines: (1) LogicHunter~\cite{logichunter}, to the best of our knowledge, the only existing fuzzer specialized for agent frameworks; (2) Fuzz4All~\cite{fuzz4all}, a general-purpose fuzzer applicable to different systems. For both baselines, we adopt their original implementation and settings, with their original models or, where a model is retired or outdated, a newer and stronger one. In particular, LogicHunter generates its tests with DeepSeek-V4~\cite{deepseek-v4}, the successor of the retired DeepSeek-V3~\cite{deepseek-v3}, and judges them with GPT-5-mini~\cite{gpt-5} as in its original paper; Fuzz4All distills its prompts with GPT-5.5~\cite{gpt-5.5} and generates its tests with Qwen3.5-35B~\cite{qwen3.5}, in place of the GPT-4~\cite{gpt-4} and StarCoder~\cite{starcoder} models that it originally used, respectively.

\parabf{Procedure.} All studied techniques are given a 24-hour time budget to fuzz each framework. LogicHunter is built for Python and thus cannot be applied to LangGraph.js and Mastra. Moreover, since LogicHunter separates test generation and verification into two stages, terminating it after 24 hours may result in no tests being verified. Therefore, we additionally allow LogicHunter to run to completion without the time limit and report its results. For \tool{}, we set the maximum workflow size \(N\) to 30 in our main experiments and investigate its impact in RQ3.

\subsection{RQ1: Comparison with Existing Fuzzing Techniques}
\label{sec:rq-comparison}

\begin{table}[b]
\caption{Comparison with existing techniques. Tests: generated tests; Bugs: new/all revealed bugs; Fail: failed tests; Rev.: failed tests that reveal a true bug; Prec.: Rev./Fail. $^\dagger$Full runs of 41 and 52 hours.}
\label{tab:comparison}
\centering
\footnotesize
\setlength{\tabcolsep}{1.75pt}
\renewcommand{\arraystretch}{0.92}
\setlength{\aboverulesep}{0.2ex}
\setlength{\belowrulesep}{0.3ex}
\begin{tabular}{@{}lrrrrrrrrrrrrrrrrrr@{}}
\toprule
& \multicolumn{6}{c}{\tool{}} & \multicolumn{6}{c}{LogicHunter} & \multicolumn{6}{c@{}}{Fuzz4All} \\
\cmidrule(l{1.75pt}r{1.75pt}){2-7} \cmidrule(l{1.75pt}r{1.75pt}){8-13} \cmidrule(l{1.75pt}){14-19}
Framework & Tests & Bugs & Fail & Rev. & Prec. & Cost & Tests & Bugs & Fail & Rev. & Prec. & Cost & Tests & Bugs & Fail & Rev. & Prec. & Cost \\
\midrule
LangGraph & 37.4k & 7/11 & 118 & 118 & 100\% & \$0 & 22.2k\rlap{$^\dagger$} & 0/3 & 95 & 3 & 3\% & \$29.97 & 2.4k & 0/0 & 14 & 0 & 0\% & \$0.63 \\
MAF & 123.1k & 5/5 & 31 & 31 & 100\% & \$0 & 10.6k & 4/5 & 86 & 36 & 42\% & \$20.20 & 1.7k & 0/0 & 1 & 0 & 0\% & \$0.34 \\
ADK & 30.0k & 5/5 & 46 & 46 & 100\% & \$0 & 13.2k & 2/2 & 21 & 4 & 19\% & \$13.75 & 2.0k & 0/0 & 8 & 0 & 0\% & \$0.16 \\
LlamaIndex & 61.0k & 4/5 & 32 & 32 & 100\% & \$0 & 5.9k & 3/3 & 14 & 3 & 21\% & \$6.87 & 1.7k & 0/0 & 85 & 0 & 0\% & \$0.20 \\
CrewAI & 22.1k & 10/11 & 119 & 119 & 100\% & \$0 & 7.6k\rlap{$^\dagger$} & 1/1 & 72 & 29 & 40\% & \$15.03 & 0.7k & 0/0 & 0 & 0 & -- & \$0.18 \\
LangGraph.js & 46.2k & 9/12 & 174 & 174 & 100\% & \$0 & n/a & n/a & n/a & n/a & n/a & n/a & 3.9k & 0/0 & 51 & 0 & 0\% & \$0.19 \\
Mastra & 17.2k & 12/14 & 100 & 100 & 100\% & \$0 & n/a & n/a & n/a & n/a & n/a & n/a & 0.5k & 0/0 & 7 & 0 & 0\% & \$0.35 \\
\midrule
Total & 337.1k & 52/63 & 620 & 620 & 100\% & \$0 & 59.5k & 10/14 & 288 & 75 & 26\% & \$85.82 & 13.0k & 0/0 & 166 & 0 & 0\% & \$2.05 \\
\bottomrule
\end{tabular}
\end{table}
\parabf{Bug Detection.}
Table~\ref{tab:comparison} compares the effectiveness and costs of all studied techniques. Since multiple failed tests can be redundant in revealing the same bug, we manually inspect whether each failed test reveals a true bug and only present the number of distinct bugs.
(1) \textit{More Detected Bugs.} Overall, \tool{} reveals 63 bugs, including 52 previously unknown ones, substantially outperforming both baselines. Specifically, \logichunter{} detects only 14 bugs, four of which (three in LangGraph and one in CrewAI) are detected after the 24-hour time budget, while \fuzzall{} fails to detect any bugs. Moreover, there is no overlap between the bugs detected by \logichunter{}  and \tool{}, not even in their types. As \logichunter{}  focuses on API-level fuzzing, its detected bugs are shallow and mainly lie in one API that mishandles an unusual argument, such as a serializer that accepts malformed input or a constructor that skips its checks, which thus can be revealed by a short test of that API. In contrast, \tool{} focuses on workflow-level fuzzing, and its detected bugs can only be exposed by API sequences and complex workflows. The baseline \fuzzall{} cannot detect even a single bug in 13.0k tests, as it only adopts the conventional oracle (e.g., crashes) for explicit bugs. It confirms the challenge revealed in previous work~\cite{agent-framework-study, logichunter} that silent semantic bugs are more prevalent in agent frameworks and crash bugs are hard to trigger for API-level testing. In summary, the results show not only the superior bug detection effectiveness of \tool{} but also its complementarity to existing techniques.
(2) \textit{High Precision.} Beyond a larger number of detected bugs, \tool{} also achieves 100\% precision, i.e., all 620 failed tests reported by \tool{} reveal true bugs without any false positive. In contrast, \logichunter{}, whose test oracle is decided by LLMs, exhibits a low precision of 26\%, i.e., only 75 of its 288 failed tests  reveal true bugs while the remaining are all false positives. The results show that the reference semantics, together with the framework-specific conditions, is reliable for differential testing across all seven frameworks.
(3) \textit{Efficiency and Model Costs.} Unlike \logichunter{} and \fuzzall{}, which leverage LLMs for test generation, \tool{} generates tests based on its workflow language without relying on LLMs. As a result, \tool{} achieves substantially higher test generation efficiency. Within the same 24-hour time budget, \tool{} generates 324.1k more tests than \fuzzall{} on the seven frameworks. On the five Python frameworks that \logichunter{} supports, \tool{} generates 273.7k tests, while \logichunter{} only generates 59.5k even in its full runs. Moreover, \tool{} incurs no model inference costs, whereas the baselines incur costs of up to \$30 for fuzzing a single framework (e.g., \logichunter{} on LangGraph).

\begin{figure}[t]
\centering
\includegraphics[width=\linewidth]{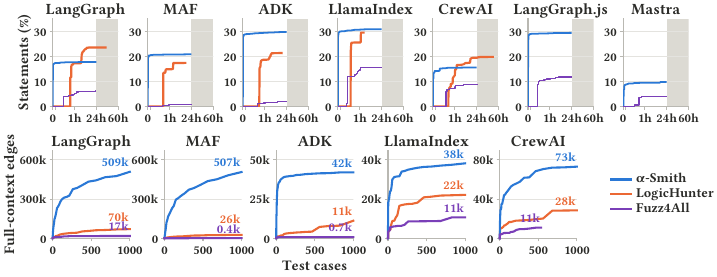}
\caption{Statement coverage over time (top), with the first hour on a log scale after its first minute and the baselines that ran past 24 hours on the shaded stretch, and edge coverage as test cases accumulate (bottom).}
\label{fig:coverage}
\end{figure}

\parabf{Coverage.}
Figure~\ref{fig:coverage} presents both the statement coverage and edge coverage of the tests generated by each technique during the fuzzing campaign. For statement coverage, \tool{} achieves coverage higher than or comparable to that of the baselines on most frameworks. On LangGraph and CrewAI,  \logichunter{} ends slightly higher than \tool{}, with 23.5\% and 19.8\% against 17.8\% and 15.6\%. The main reason is that \logichunter{} tests different APIs one by one, thus naturally accumulating its coverage. However, testing individual APIs in isolation also makes its tests shallow. Based on our statistics, each test generated by \logichunter{} executes a median of only 43 statements, and each test of \fuzzall{} likewise executes a median of only 189. In contrast, \tool{} generates workflow-level tests, each of which runs a whole agent application and executes a median of 2{,}268 statements. With such large tests, \tool{} achieves near-saturated statement coverage at a very early stage of fuzzing (i.e., within six minutes) across all studied frameworks.

As statement coverage only measures whether individual statements are executed, we further measure context-sensitive edge coverage~\cite{angora}. It counts each step from one statement to the next once for every distinct call stack, and each such pair is a \emph{full-context edge}. A workflow that composes the same components in a different way can make the framework run the same statements under new call stacks. It then covers new full-context edges, even where statement coverage does not grow. Since only the Python runtime provides line-level tracing with call stack information among the runtimes under study, we measure it on  the five Python-based frameworks. Given the high cost of computing context-sensitive edge coverage, for each technique, we draw 1{,}000 of its tests at random, or all of them where it ran fewer, and count the full-context edges they cover as tests accumulate. As shown in the bottom row of Figure~\ref{fig:coverage}, \tool{} achieves substantially higher edge coverage than both baselines at every number of tests. On every framework, its first 22 tests already cover more full-context edges than all 1{,}000 tests of \logichunter{}, and its first two cover more than all test cases of \fuzzall{}. Over all sampled tests, \tool{} achieves 1.7 to 19.5 times the edge coverage of \logichunter{}, and 3.6 to 1{,}381 times that of \fuzzall{}. On LangGraph and CrewAI, where \logichunter{} covers more statements, \tool{} actually achieves 7.3 and 2.6 times the edge coverage of \logichunter{}. Overall, the coverage results reflect the greater diversity and complexity of the tests generated by \tool{}.

\subsection{RQ2: Bug Characteristics}\label{sec:rq-bugs}

\newsavebox{\bugstable}
\savebox{\bugstable}{\footnotesize\setlength{\tabcolsep}{2pt}\renewcommand{\arraystretch}{1.01}\setlength{\aboverulesep}{0.2ex}\setlength{\belowrulesep}{0.3ex}%
\begin{tabular}{@{}l r r<{\hspace{2.5pt}} r<{\hspace{3.5pt}} r<{\hspace{4pt}} r<{\hspace{4.5pt}} r<{\hspace{6pt}} r<{\hspace{2pt}} r<{\hspace{3.5pt}}@{}}
\toprule
 & \multicolumn{2}{c}{Bugs} & \multicolumn{2}{c}{Status} & \multicolumn{2}{c}{Explicit} & \multicolumn{2}{c@{}}{Silent} \\
\cmidrule(lr){2-3}\cmidrule(lr){4-5}\cmidrule(lr){6-7}\cmidrule(l){8-9}
Framework & \multicolumn{1}{c}{\scriptsize All} & \multicolumn{1}{c}{\scriptsize New} & \multicolumn{1}{c}{\scriptsize Conf.} & \multicolumn{1}{c}{\scriptsize Fixed} & \multicolumn{1}{c}{\scriptsize Crash} & \multicolumn{1}{c}{\scriptsize Hang} & \multicolumn{1}{c}{\scriptsize Res.} & \multicolumn{1}{c@{}}{\scriptsize Exec.} \\
\midrule
LangGraph & 27 & 16 & 3 & 3 & 8 & 2 & 7 & 10 \\
MAF & 9 & 9 & 9 & 4 & 1 & 0 & 1 & 7 \\
ADK & 8 & 7 & 7 & 4 & 2 & 0 & 0 & 6 \\
LlamaIndex & 9 & 8 & 2 & 2 & 5 & 2 & 1 & 1 \\
CrewAI & 18 & 17 & 7 & 6 & 4 & 0 & 8 & 6 \\
LangGraph.js & 19 & 16 & 2 & 2 & 4 & 0 & 6 & 9 \\
Mastra & 18 & 16 & 14 & 6 & 1 & 1 & 9 & 7 \\
\midrule
Total & 108 & 89 & 44 & 27 & 25 & 5 & 32 & 46 \\
\bottomrule
\end{tabular}}
\begin{wraptable}{R}{\wd\bugstable}
\vspace{-\intextsep}
\setlength{\abovecaptionskip}{2pt}
\caption{Detected bugs per framework.}
\label{tab:bugs}
\usebox{\bugstable}
\vspace{-\intextsep}
\end{wraptable}

Besides the 24-hour fuzzing campaign of RQ1, we ran \tool{} in further campaigns, and together they found 108 bugs across all seven frameworks (including the 63 bugs of RQ1). Table~\ref{tab:bugs} summarizes these bugs. Of the 108 bugs, 89 are previously unknown, of which the developers have confirmed 44 and fixed 27. None of the others has been rejected, and contributors outside the development teams have independently reproduced 24 of them. In addition, none of these bugs can be detected by LogicHunter or Fuzz4All.

\parabf{Bug Types.} Of the 89 new bugs, 68 involve the mechanisms that pause, checkpoint, or resume a run, where the agent application waits for a human and survives a failure; the remaining 21 arise within a single uninterrupted run, e.g., in parallel execution or failure handling.
We further categorize the 89 bugs into five types by their consequence for the application: (1) incorrect human-in-the-loop interactions (20 bugs), e.g., MAF delivers a human response to the wrong request; (2) incorrect failure handling (15 bugs), e.g., LangGraph and LangGraph.js retry a failed node indefinitely when it requests human input before it fails; (3) redundant execution (15 bugs), e.g., ADK repeats the side effects of an already completed node; (4) incorrect state management or control flow (30 bugs), e.g., a LangGraph subgraph returns the output of its previous execution; and (5) concurrency failures (9 bugs), including deadlocks and crashes. Notably, each bug type is observed in four to seven frameworks, suggesting that these bugs reflect common reliability challenges across agent frameworks rather than framework-specific implementation issues.

\parabf{Oracle Contribution.}
As shown in Table~\ref{tab:bugs}, of the 108 bugs, 25 manifest as crashes and five as hangs, while the vast majority (78 bugs) manifest as silent failures that can only be detected by our differential oracle. In particular, among the 78 silent bugs, result-level checking reveals 32 (Res.), e.g., a retry in LangGraph.js calls a failing service more often than in the reference execution, and execution-level checking reveals the other 46 (Exec.). Among these 46 bugs, all three types of invariants contribute comparably: contract invariants reveal 16, e.g., Mastra reruns a step on an empty state that violates the input schema of its contract; interaction invariants reveal 17, e.g., MAF repeats an already answered human request; and linearity invariants reveal 13, e.g., ADK reports a node complete twice. Across frameworks, neither mechanism dominates: result-level checking reveals more silent bugs in CrewAI and Mastra, and execution-level checking at least as many in the other five. Overall, the distribution confirms the effectiveness of the three oracles in \tool{}, with a particularly critical contribution of the differential oracle based on the reference semantics.

\subsection{RQ3: Ablation}
\label{sec:rq-design}

We further evaluate the contribution of two key designs in \tool{}, i.e., the inference rules and framework-specific conditions of our proposed contract system. Moreover, we also study the impact of the maximum workflow size on test generation efficiency and bug detection.

\begin{table}[t]
\caption{Ablation of contract-guided workflow synthesis. The counts in (a) are summed over five 30-second generation runs, and the values in (b) and (c) are averaged over three four-hour runs, with each bug cell also giving the distinct bugs of all three runs (mean/all). Rand.: random generation. Con.: construction. Met/Viol.: test cases that meet/violate the framework-specific conditions. +Bugs: bugs that no meeting test case reveals.}
\label{tab:ablation}
\centering
\footnotesize
\setlength{\tabcolsep}{0pt}
\renewcommand{\arraystretch}{0.92}
\setlength{\aboverulesep}{0.2ex}
\setlength{\belowrulesep}{0.3ex}
\resizebox{\linewidth}{!}{%
\begin{tabular}[t]{@{}l@{\hspace{4pt}}r@{\hspace{4pt}}r@{\hspace{3pt}}r@{\hspace{4pt}}r@{\hspace{3pt}}r@{}}
\toprule
& \multicolumn{5}{c@{}}{(a) Inference rules} \\
\cmidrule(l){2-6}
& & \multicolumn{2}{c}{Valid} & \multicolumn{2}{c@{}}{\({>}\,10\) nodes} \\
\cmidrule(lr){3-4} \cmidrule(l){5-6}
Framework & Drawn & Rand. & Con. & Rand. & Con. \\
\midrule
LangGraph & 1.57M & 1,709 & 11,131 & 6 & 4,063 \\
MAF & 1.57M & 1,619 & 11,178 & 6 & 4,069 \\
ADK & 1.67M & 2,308 & 14,517 & 10 & 4,874 \\
LlamaIndex & 1.57M & 1,643 & 11,229 & 7 & 3,988 \\
CrewAI & 1.57M & 1,607 & 11,178 & 3 & 4,056 \\
LangGraph.js & 1.55M & 1,681 & 11,299 & 8 & 4,017 \\
Mastra & 1.55M & 1,640 & 11,127 & 3 & 4,082 \\
\midrule
Total & 11.04M & 12,207 & 81,659 & 43 & 29,149 \\
\bottomrule
\end{tabular}%
\hspace{10pt}%
\begin{tabular}[t]{@{}r@{\hspace{4pt}}r@{\hspace{3pt}}r@{\hspace{4pt}}r@{\hspace{3pt}}r@{\hspace{3pt}}r@{\hspace{3pt}}r@{}}
\toprule
\multicolumn{7}{@{}c@{}}{(b) No framework-specific conditions} \\
\cmidrule{1-7}
& \multicolumn{2}{c}{Met} & \multicolumn{4}{c@{}}{Viol.} \\
\cmidrule(lr){2-3} \cmidrule(l){4-7}
Tests & Bugs & Prec. & Bugs & +Bugs & Prec. & Share \\
\midrule
15.5k & 9.7/12 & 100\% & 6.3/9 & 0.3/1 & 73\% & 6.4\% \\
47.4k & 3.3/4 & 100\% & 1.0/1 & 0.0/0 & 14\% & 1.5\% \\
13.9k & 4.7/6 & 100\% & 1.3/2 & 0.0/0 & 5\% & 2.4\% \\
24.1k & 4.7/5 & 100\% & 0.7/1 & 0.0/0 & 9\% & 1.0\% \\
11.0k & 7.3/12 & 100\% & 5.0/6 & 0.3/1 & 76\% & 12.2\% \\
25.9k & 10.7/13 & 100\% & 5.0/7 & 0.3/1 & 78\% & 5.9\% \\
3.4k & 13.0/16 & 100\% & 3.7/7 & 0.0/0 & 82\% & 0.9\% \\
\midrule
141.1k & 53.3/68 & 100\% & 23.0/33 & 1.0/3 & 46\% & 3.7\% \\
\bottomrule
\end{tabular}%
\hspace{10pt}%
\begin{tabular}[t]{@{}r@{\hspace{3pt}}r@{\hspace{3pt}}r@{\hspace{4pt}}r@{\hspace{3pt}}r@{\hspace{3pt}}r@{\hspace{4pt}}r@{\hspace{3pt}}r@{\hspace{3pt}}r@{}}
\toprule
\multicolumn{9}{@{}c@{}}{(c) Workflow size} \\
\cmidrule{1-9}
\multicolumn{3}{@{}c}{\(N=10\)} & \multicolumn{3}{c}{\tool{} (\(N=30\))} & \multicolumn{3}{c@{}}{\(N=60\)} \\
\cmidrule(r){1-3} \cmidrule(lr){4-6} \cmidrule(l){7-9}
Tests & Bugs & Prec. & Tests & Bugs & Prec. & Tests & Bugs & Prec. \\
\midrule
27.3k & 8.3/9 & 100\% & 15.7k & 9.3/11 & 100\% & 11.7k & 8.7/10 & 100\% \\
80.8k & 3.7/4 & 100\% & 47.3k & 3.3/4 & 100\% & 31.6k & 4.3/5 & 100\% \\
24.3k & 4.7/5 & 100\% & 13.8k & 4.3/5 & 100\% & 10.6k & 5.0/5 & 100\% \\
41.3k & 5.0/5 & 100\% & 24.6k & 4.7/5 & 100\% & 17.4k & 5.7/7 & 100\% \\
20.2k & 6.0/7 & 100\% & 11.2k & 7.0/10 & 100\% & 8.0k & 6.0/7 & 100\% \\
44.8k & 10.0/13 & 100\% & 26.0k & 11.0/12 & 100\% & 18.3k & 10.7/12 & 100\% \\
4.2k & 12.7/14 & 100\% & 3.4k & 13.7/16 & 100\% & 2.9k & 12.7/13 & 100\% \\
\midrule
242.9k & 50.3/57 & 100\% & 142.0k & 53.3/63 & 100\% & 100.4k & 53.0/59 & 100\% \\
\bottomrule
\end{tabular}%
}
\end{table}

\parabf{Inference Rules.} The inference rules exclude the inherently ill-formed workflows, which have no expected result that the reference semantics could provide, and guide the construction of all others. Without this guidance, a natural alternative is random generation, which composes workflows at random and only afterwards keeps the valid ones, i.e., those that pass the same checks as in our construction. We compare contract-guided construction with this alternative under the same settings and time, i.e., five runs of 30 seconds on each framework. To isolate the inference rules, both leave out the framework-specific conditions, so that each yields exactly the workflows that are valid under the inference rules alone. Since the two methods differ only in generation, we compare their generated workflows without running them. As shown in Table~\ref{tab:ablation}(a), only 0.11\% of the 11.04 million randomly generated workflows are valid. Random generation thus wastes almost all its draws on workflows that have no expected result, whereas our construction checks each node as soon as it is built and redraws only the part that fails, generating 6.7 times as many valid workflows within the same time. The gap widens for large workflows (i.e., with more than 10 nodes), as every one of their many compositions must satisfy the rules, which a randomly generated workflow can rarely achieve. Specifically, contract-guided construction generates 29,149 large workflows, while random generation yields only 43, and 82\% of its valid workflows have at most 5 nodes.
However, it is precisely such large workflows that reveal most bugs: among one randomly selected revealing test for each of the 108 bugs in RQ2, the median size is 12 nodes (up to 26) and the median depth is 6 (up to 10). Random generation can thus rarely reach the complex structures where bugs lie.

\parabf{Framework-Specific Conditions.} The framework-specific conditions exclude compositions on which the reference execution of the workflow is well defined yet some framework executes the equivalent application differently by design. On these compositions, the actual execution of the application may deviate from the reference execution even when the framework is correct, and the deviation would be reported as a false positive rather than a bug. Excluding them should thus improve precision, yet it might also miss bugs. To measure both effects, we compare \tool{} with a variant that drops the conditions and executes every workflow that is valid under the inference rules alone. We run both for four hours on each of the seven frameworks on the same machine, three times each, and further divide the variant's test cases into those that meet the conditions and those that violate them, as shown in Table~\ref{tab:ablation}(b). By definition, each violating test contains one of the excluded compositions, which all concern how a framework runs parallel branches, retries failed nodes, or resumes interrupted calls, so the violating ones concentrate on the most intricate mechanisms of frameworks. Therefore, although they account for only 3.7\% of the executed tests, they reveal 23.0 bugs per run. However, with such a small proportion, they also introduce all the false positives, which make up approximately 16\% of the failed tests. Specifically, of the 1,797 tests that failed over three runs, 553 violate a condition, and 296 of them are false positives that arise from the documented mechanisms of frameworks rather than bugs. Meanwhile, even though the violating tests naturally tend to reveal bugs through the compositions they contain, excluding them in fact imposes little restriction on the bug detection effectiveness of \tool{}. In particular, the variant executes a comparable number of tests to \tool{} (141.1k vs. 142.0k), its tests that meet the conditions detect the same number of bugs per run as \tool{} (53.3 on average), and the violating ones add only 1.0 bug per run that those meeting the conditions never reveal, all of which are among the 108 bugs already detected by \tool{} across our experiments.

\parabf{Maximum Workflow Size.} The maximum workflow size \(N\), i.e., the upper bound on the number of nodes, controls a trade-off between workflow complexity and test execution throughput. A larger \(N\) allows more complex interactions among components within a workflow, but larger workflows also take longer to generate and execute, so fewer of them can be explored within the same time. To examine this trade-off, we compare \tool{} (\(N=30\)) with two variants that use \(N=10\) and \(N=60\), under the same setup as above, i.e., four hours on the same machine, three times each. As shown in Table~\ref{tab:ablation}(c), neither higher throughput nor higher complexity alone leads to better bug detection. With \(N=10\), \tool{} executes 1.2--1.8 times as many test cases as with \(N=30\), yet detects fewer bugs both per run (50.3 vs. 53.3) and across all three runs (57 vs. 63), suggesting the importance of exploring complex workflows. With \(N=60\), in contrast, it executes only 0.7--0.8 times as many test cases as with \(N=30\) and detects no more bugs (53.0 per run and 59 across three runs). Moreover, although \(N=60\) detects bugs faster at first, \(N=30\) keeps discovering more bugs in the last two hours, with 6.3 additional bugs on average, compared to 3.7 with \(N=10\) and 3.3 with \(N=60\). Overall, \(N=30\) strikes a reasonable balance between workflow complexity and test execution throughput, and we thus adopt it as the default setting in our experiments.

%% file: sections/threats.tex
\section{Threats to Validity}
\label{sec:threats}
\textit{Internal Validity.} A potential threat is that in external interaction modeling, using scripted models instead of live model inference may raise concerns about whether the detected bugs manifest in real agent applications. However, these bugs reside in the framework runtime, which interacts with models only through their interfaces, and each script represents a feasible model interaction. To mitigate this threat, we replace the scripted replies with real-time model invocation (i.e., DeepSeek-V4~\cite{deepseek-v4}) in our generated bug-revealing tests, and all the 108 bugs detected in RQ2 can still be reproduced. These results suggest that scripted models preserve bug detection while ensuring deterministic interactions and avoiding the cost and latency of live model inference.

\noindent\textit{External Validity.} A potential threat concerns the scope of our workflow language, which does not cover all mechanisms supported by agent frameworks and may thus limit the generalizability of our results. To mitigate this threat, we focus on the most common and fundamental mechanisms underlying agent applications. Moreover, our workflow language is designed to be extensible: new mechanisms can be incorporated through lightweight extensions that define additional atoms or composites with their associated contracts and semantics, which are still built upon the main approach of the workflow synthesis and differential oracle proposed in this work.

%% file: sections/conclusion.tex
\section{Conclusion}
\label{sec:conclusion}

This work presented \tool{}, the first workflow-level generation-based fuzzing technique for agent frameworks. Built on a unified workflow language, \tool{} synthesizes complex yet well-formed workflows guided by a contract system and translates them into equivalent agent applications implemented with the framework under test. A reference semantics determines the reference execution of each workflow, and any deviation from it in the actual execution of an equivalent application reveals a bug in the underlying framework. On seven widely used agent frameworks, the tests generated by \tool{} significantly outperform state-of-the-art specialized framework fuzzers and general-purpose fuzzers in bug detection and code coverage. \tool{} in total detects 108 bugs in mainstream agent frameworks: 89 of them are previously unknown, of which 44 have been confirmed and 27 have been fixed by framework developers.

%% file: sections/data_availability.tex
\section*{Data Availability}
The source code of \tool{} and the data of every research question are publicly available~\cite{alphasmith2026}.